\documentclass[12pt]{article}
\pdfoutput=1
\usepackage{amsmath,amssymb,color,epsfig,draft}
\usepackage{booktabs}
\usepackage{textcomp}
\usepackage{graphicx}
\usepackage{setspace}
\usepackage{braket}
\usepackage{physics}
\usepackage{slashed}
\usepackage{simplewick}
\usepackage{cancel}
\usepackage{extarrows}
\usepackage[offset=1.25em]{simpler-wick}
\usepackage{tcolorbox}
\usepackage{tikz}

\usepackage{tikz-cd}

\usepackage{youngtab}
\Yboxdim{4pt}
\makeatletter
\@addtoreset{equation}{section}
\makeatother

\newcommand{\bpm}{\begin{pmatrix}}
\newcommand{\epm}{\end{pmatrix}}

\def\0{{\sst{(0)}}}
\def\1{{\sst{(1)}}}
\def\2{{\sst{(2)}}}
\def\3{{\sst{(3)}}}
\def\4{{\sst{(4)}}}
\def\5{{\sst{(5)}}}
\def\6{{\sst{(6)}}}
\def\7{{\sst{(7)}}}
\def\8{{\sst{(8)}}}
\def\sst#1{{\scriptscriptstyle #1}}

\def\ie{\begin{equation}\begin{aligned}}
\def\fe{\end{aligned}\end{equation}}

\newtheorem{conj}{Conjecture}

\begin{document}

\renewcommand\arraystretch{1.5}

\begin{titlepage}

\begin{center}

\title{Following Black Hole microstates in the D1D5 system}
\author{Chi-Ming Chang$^{a,b}$, and Haoyu Zhang$^{c}$}

\address{${}^a$Yau Mathematical Sciences Center (YMSC), Tsinghua University, Beijing 100084, China}

\address{${}^b$Beijing Institute of Mathematical Sciences and Applications (BIMSA) \\ Beijing 101408, China}

\address{${}^c$ Department of Physics and Astronomy \\
University of Southern California,
Los Angeles, CA 90089, USA }

\email{cmchang@tsinghua.edu.cn, haoyuz64@usc.edu }

\end{center}

\begin{abstract}
We study the D1--D5 CFT associated with compactification on $T^4$ to second order in the conformal perturbation theory about the orbifold point. We show that the entries of the Hamiltonian matrix, up to an overall factor, are polynomials in the rank $N=N_{D1}N_{D5}$. The eigenvalues of the Hamiltonian matrix are therefore algebraic functions in $N$, whose trajectories can be followed as $N$ varies. This provides a classification of BPS states into monotone states that saturate the BPS bound at generic $N$, and fortuitous states that saturate the BPS bound only at special integer $N$. We further conjecture with supporting evidence that the monotone partition function stabilizes for fixed quantum numbers at some large enough $N$ and is equal to the supergravity multi-graviton partition function.

\end{abstract}

\end{titlepage}
\tableofcontents

\section{Introduction}
Inspired by the prescription for following \(N\) in the
\(\mathcal{N}=4\) SYM theory \cite{Budzik:2023vtr} and the \(\mathcal{N}=2\) supersymmetric SYK model \cite{Chang:2024lxt}, we investigate
the \(N\)-dependence of the D1-D5 spectrum by analytically
continuing the second-order lifting Hamiltonian to noninteger \(N\). 

The D1-D5 system is one of the most studied holographic systems, where the celebrated Strominger-Vafa counting of black hole microstates was carried out \cite{Strominger:1996sh}. The conformal manifold of this system has an exactly solvable point described by the symmetric product orbifold theory \cite{Aharony:2024fid}. The duality between the symmetric product orbifold theory and the tensionless string with pure NSNS flux has been worked out in detail in \cite{Eberhardt:2018ouy,Eberhardt:2019ywk}. One can turn on RR flux by doing an exactly marginal deformation in the twisted sector around the orbifold point \cite{Gaberdiel:2023lco,Gaberdiel:2025smz}. The perturbative Hamiltonian of the D1-D5 system about the orbifold point has been studied in detail in the literature at both large $N$ and finite $N$ \cite{Gava:2002xb,Avery:2010er,Guo:2019ady,Guo:2020gxm,Gaberdiel:2023lco,Frolov:2023pjw,Gaberdiel:2024nge,Gaberdiel:2025smz,Gaberdiel:2026uaw,Zhang:2026jnf, Bintanja:2026uwk,Benjamin:2026woz}.

We study the perturbative Hamiltonian for the $\frac{1}{4}$-BPS states about the orbifold point ${\rm Sym}^N (T^4)$ as a function of $N$ in this paper. Even though the dimension of the Hilbert space is different at different integers $N$, we define a covering space for which the Hamiltonian is of fixed size and can be analytically continued to any real $N\neq0, 1$. 
We discuss the analytic property in $N$ of the Hamiltonian in the covering space. The energy levels of the physical Hamiltonian are contained in the energy levels of the covering space Hamiltonian, as explained in detail in the paper. 

The following $N$ prescription has a natural connection with the notion of fortuity \cite{Chang:2024zqi}, which has been conjectured to be a key property of the supersymmetric black hole microstates. Fortuity has been studied in various holographic systems \cite{Chang:2022mjp,Choi:2022caq,Choi:2023znd,Choi:2023vdm,Chang:2024zqi,Chang:2024lxt,deMelloKoch:2024pcs,Chang:2025rqy,Hughes:2025car,Chen:2025sum,Kim:2025vup,Chang:2025wgo,Belin:2025hsg,Choi:2025pqr,Behan:2025hbx,Giusto:2026rpl,Behan:2026her,Choi:2026faq,Chae:2026vgn,Kim:2026mch,deMelloKoch:2026sbd,deMelloKoch:2026cvn}. From the following $N$ perspective, it's natural to study how the eigenvalues of the covering space Hamiltonian change as $N$ varies. Monotone states are states of zero eigenvalues for all $N$ (integer or non-integer), while fortuitous states only become zero eigenvalues at special integer $N$s. Moreover, by following the eigen-trajectories of fortuitous 
states from small $N$ to large $N$, fortuitous states smoothly transit to massive string states. 

Our analysis also sheds light on the interpretation of
monotone
states. In the early studies of the fortuity in the D1-D5 system \cite{Chang:2025rqy,Hughes:2025car}, it was not clear what the relationship was between monotone states at finite $N$ and multi-gravitons at large $N$. The monotone space contains more states than the naive application of the stringy exclusion principle to $\frac{1}{4}$-BPS multi-graviton states at large $N$. The large-$N$ multi-graviton states in general cease to be eigenstates of the Hamiltonian at finite $N$. 
However, we identify a set of eigenstates whose large $N$ limits are equal to the multi-graviton states. Therefore, the stringy exclusion principle should act on these finite $N$ eigenstates instead of the multi-graviton states at large $N$. We find encouraging evidence that this picture is true. We further conjecture that at fixed quantum numbers $(h,j,\tilde{j})$, the degeneracy of monotone states increases as $N$ increases but eventually stabilizes to the
multi-graviton degeneracy in the same charge sector at large $N$. 

The paper is organized as follows. Section 2 develops the procedure of analytically continuing the Hamiltonian as a function of $N$.
We numerically plot how the eigenvalues of the analytically continued Hamiltonian change as $N$ varies. Section 3 defines the monotone subspace and fortuitous space and discusses the relation between monotone states and multi-gravitons, and fortuitous states and massive strings.

\noindent\textbf{Note added:} As this paper was being finalized,
we were informed by Marcel Hughes and Masaki Shigemori that
they had independently obtained results that partially overlap
with ours, to appear in forthcoming work\cite{Hughes:2026xxx}.

\section{Following N}
\subsection{Review of the perturbed Hamiltonian in D1-D5}
Symmetric product orbifold theory of the $T^4$ sigma model sits at the conformal manifold of the D1-D5 CFT. States in the symmetric product orbifold at a given $N$ can be organized by the cycle shape, defined by 
\be
(w_1,w_2,w_3,...)
\ee
labeling cycles of different lengths, with the restriction that the total length of cycles equals $N$. Turning on the exactly marginal deformation in the twisted sector \cite{Gaberdiel:2023lco} probes the neighborhood of the orbifold point in the conformal manifold. We study the second-order deformed Hamiltonian within the space of orbifold $\frac{1}{4}$-BPS (right-moving BPS) states. We focus throughout on the NS-NS sector. 

The second-order deformed Hamiltonian can be written as the anti-commutator of the first-order deformed right-moving supercharge $Q$. We follow the convention of $Q$ actions used in \cite{Chang:2025rqy,Chang:2025wgo}, key  properties of which used in this paper are: 
\begin{itemize}
    \item $Q$ maps states to states with different cycle shapes. It can either split a single cycle into two cycles or join two separate cycles into a longer cycle. The amplitude of each transition can be computed utilizing the covering map analysis \cite{Lunin:2000yv,Lunin:2001pw}.
    \item $Q^2=0$, hence $Q$ acts as the differential on a cochain complex spanned by the free BPS states. The right-moving R charge labels the cohomological degree of the complex $p=2\tilde{j}$.
    \item Under the right-moving outer automorphism, the supercharge cochain complex can be refined into $N$ cochain complexes, each of different length\cite{Chang:2025wgo,Hughes:2026qqn}. Consequently, the deformed Hamiltonian is block diagonal. 
\end{itemize}
We focus on the longest cochain complex consisting of $2N-1$ cochain spaces.

\subsection{Analytic continuation in $N$}\label{sec:Analytically_continue_N} 
In this subsection, we address the question: How to analytically continue $N$ if each supercharge cochain complex at different integer $N$ is of different length? The key observation is that, at the orbifold point, in the sector with fixed quantum numbers $(h,j,\tilde{h} = \tilde{j})$, the allowed non-trivial cycle shapes become independent of $N$ for sufficiently large $N$ and the degeneracies of orbifold states increases first as $N$ increases and eventually stabilize after a finite $N$. More explicitly, denoting the complex refined by the quantum numbers $(h,j,\tilde{j})$ by $V_N$, there exist isomorphisms
\ie
\pi_{N,N+1}:~V_{N+1}\xrightarrow{\sim} V_{N}
\fe
for $N\ge N_0$, where $N_0$ is defined as the smallest value of $N$ such that
$\pi_{N,N+1}$ is an isomorphism for all $N\geq N_0$. It is a finite integer that depends on the chosen quantum numbers $(h,j,\tilde{j})$. 

Let us give a procedure of choosing a basis universally for the complexes $V_N$ with $N\ge N_0$. We first note that a length-$w$ cycle carries left-moving (holomorphic) dimension $h=\frac{w^2-1}{4w}$ when $w$ is odd and $h=\frac{w}{4}$ when $w$ is even, and all the left-moving excitations carry positive $h$. The length-one cycle without any excitation has $h=0$ and will be referred as a trivial cycle. The length-one cycles with excitations and the cycles of length greater than one with or without excitations are referred as non-trivial cycles. All non-trivial cycles carry positive $h$ or $\tilde{j}$. In a sector with fixed quantum numbers $(h,j,\tilde{j})$, we construct the basis by distributing the quantum numbers $(h,j,\tilde{j})$ to nontrivial cycles. Due to the positivity of the $h+\tilde{j}$ carried by the nontrivial cycles, there are finitely many ways of such distributions, and we get a finite basis, denoted by $\{\ket{{\bf e}_i}\}$. We define the covering space (cochain complex) as the span of this basis, $\widetilde V:={\rm span}\{\ket{{\bf e}_i}\}$. We have $V_N = \widetilde V$ for all $N\ge N_0$.\footnote{More precisely, the covering space $\widetilde V$ of the physical space $V_N$ are related by a trivial isomorphism that we will ignore throughout this paper.}

The cycle shapes with finitely many nontrivial cycles can be conveniently organized in the supercharge cochain complex according to the cohomological degree $2\tilde j$. After the states' degeneracy is stabilized,  the covering $Q$-complex $\widetilde V$ consists of the following cycle shapes:
\bea\label{eqn:supercharge_cochain_complex}
0\rightarrow (1^N)\rightarrow (1^{N-2},2)\rightarrow 
\begin{matrix}
(1^{N})\\ (1^{N-3},3)\\
(1^{N-4},2,2)
\end{matrix}
\rightarrow  
\begin{matrix}
(1^{N-2},2)\\
(1^{N-4},4)\\
(1^{N-5},2,3)\\
(1^{N-6},2,2,2)
\end{matrix}
\rightarrow \cdots
\eea
where $1^{N-i}$ for order one $i\in \mathbb{Z}_{\ge 0}$ are trivial cycles.

At the free orbifold point, the inner products between the basis vectors of $\widetilde V$ with fixed $(h,j,\tilde{j})$ give a finite dimensional Gram matrix \({\bf G}(N)\). More explicitly, we have
\ie\label{eqn:GramG}
{\bf G}_{ij}(N)=\langle {\bf e}_i|{\bf e}_j\rangle\,.
\fe
In our basis, \({\bf G}_p(N)\) is diagonal with $i$-th diagonal entry equal to $\Gamma(N-L_i+1)^{-1}$ up to $N$-independent factors, where $L_i$ is the total length of non-trivial cycles of the $i$-th state. Hence, the entry is zero whenever $N$ is an integer and smaller than the total effective cycle length. Since the entries of the Gram matrix are Gamma functions, the finite-dimensional Gram matrix \({\bf G}_p(N)\) can be analytically continued away from the integer values of $N$. For integer $N<N_0$, the inner product matrix develops a nontrivial null space, and the complex $V_N$ can be obtained by quotienting out the null space from the covering space $\widetilde V$, i.e.\footnote{More precisely, we have $V_N \cong \widetilde V / \ker {\bf G}(N)$, but again we ignore this isomorphism.}
\ie\label{eqn:V_N-quotient}
V_N = \widetilde V / \ker {\bf G}(N)\,.
\fe
We write the quotient map by
\ie
\pi_N:~\widetilde V\to V_N\,.
\fe
More explicitly, the quotient map $\pi_N$ acts on a state $\ket v\in \widetilde V$ as
\ie
\pi_N \ket v = [\ket v]\,,
\fe
where $[\ket v]\in V_N$ denotes the equivalence class, i.e. $[\ket v]=[\ket v+\ket k]$ for any $\ket k\in \ker {\bf G}(N)$. The basis $\{\ket{{\bf e}_i}\}$ gives an over-complete basis $\{[\ket{{\bf e}_i}]\}$ for the quotient space $V_N$.

The (second-order) deformed Hamiltonian $H_N$ in the fixed $(h,j,\tilde{j})$-sector with $N\ge N_0$ has a finite dimensional matrix representation $\widetilde {\bf H}(N)$ in the basis $\{\ket {{\bf e}_i}\}$,
\ie
H_N\ket{{\bf e}_i}=\sum_j\ket{{\bf e}_j}\widetilde {\bf H}_{ji}(N)\,.
\fe
As demonstrated in Appendix \ref{appendix:NdependenceofH}, the matrix elements $\widetilde {\bf H}_{ij}(N)$, up to an overall factor of $N^{-1}(N-1)^{-1}$, are at most second order polynomials in $N$, which can be analytically continued to real values of $N$. As a consequence, the anomalous dimensions, i.e., the eigenvalues of $\widetilde {\bf H}(N)$, can also be followed to non-integer values of $N$. We define the covering Hamiltonian $\widetilde H_N$ action on the covering space $\widetilde V$ by
\ie\label{eqn:H_N-on-basis}
\widetilde H_N\ket{{\bf e}_i}=\sum_j\ket{{\bf e}_j}\widetilde {\bf H}_{ji}(N)\quad \text{for}~N\in\mathbb{ R}\setminus\{0,1\}\,.
\fe
Note that the matrix $\widetilde {\bf H}(N)$ is in general non-Hermitian, and need not commute with the Gram matrix ${\bf G}(N)$. At most we have the matrix identity 
\be
\widetilde {\bf H}(N)^\dagger {\bf G}(N)={\bf G}(N)\widetilde {\bf H}(N)\,,
\label{eqn:Htcommutes_G} \ee
by a simple computation.

For the Hamiltonian $H_N$ to admit a well-defined action on the quotient space $V_N$ at integer $N< N_0$, we need to show that the $\widetilde H_N$ preserves the null space $\ker {\bf G}(N)$. We prove this statement in \ref{appendix:NdependenceofH}.
The Hamiltonian $H_N$ action on the quotient space $V_N$ for integer $N< N_0$ is given by
\ie\label{eqn:H_N-physical}
H_N\,[\ket{{\bf e}_i}]:= \sum_j[ \ket{{\bf e}_j}]\widetilde {\bf H}_{ji}(N).
\fe
The spectrum of the Hamiltonian $H_N$ at integer $N$ is equal to that of $\widetilde H(N)$ evaluated at the same integer $N$, after subtracting the spectrum associated with the kernel of the Gram matrix. Therefore, every physical eigenvalue occurs in the raw spectrum. 

By definition \eqref{eqn:H_N-physical}, we find the quotient map $\pi_N$ commutes with the Hamiltonian $H_N$ in the sense that 
\ie\label{eqn:H_pi_comm}
 H_N \pi_N\ket{{\bf e}_i}= H_N [\ket{{\bf e}_i}]= \sum_j[ \ket{{\bf e}_j}]\widetilde {\bf H}_{ji}(N)=\pi_N\sum_j \ket{{\bf e}_j}\widetilde {\bf H}_{ji}(N)=\pi_N \widetilde H_N \ket{{\bf e}_i}\,,
\fe
for integer $N< N_0$.
\subsection{Following the energy spectrum}\label{subsection:following_eigenvalue}
In this subsection, we numerically follow the eigenvalues of the analytically continued Hamiltonian $\widetilde {\bf H}(N)$ for the orbifold left-moving $\frac{1}{4}$-BPS primaries, and we prove $\widetilde {\bf H}_{ji}(N)$ commutes with the analytically continued primary constraint in the appendix \ref{appendix:Ndependence_Primay}. Before presenting the eigenvalues, we take two extra steps to remove the spectral degeneracy. 

The superconformal algebra implies that a quartet of four short multiplets combine to form a long multiplet and get lifted. The components of the quartet are related by deformed supercharges; see discussions in \cite{Guo:2019ady}. Since multiplets within the same quartet have the same lifting eigenvalues, we further subtract the multiplicity of spectra that represent the descendants of incoming supercharges. Moreover, as discussed in \cite{Chang:2025wgo}, the deformed Hamiltonian commutes with two global symmetries $SU(2)_a\times SU(2)_b$. To remove this degeneracy, we present the spectrum in two Cartan weights, $(2J_{13},2J_{23})$. \footnote{Our convention for the ordering of the two global \(SU(2)\) factors is reversed relative to \cite{Chang:2025wgo,Zhang:2026jnf}.}

\begin{figure}[H]
    \centering
    \includegraphics[width=\linewidth]{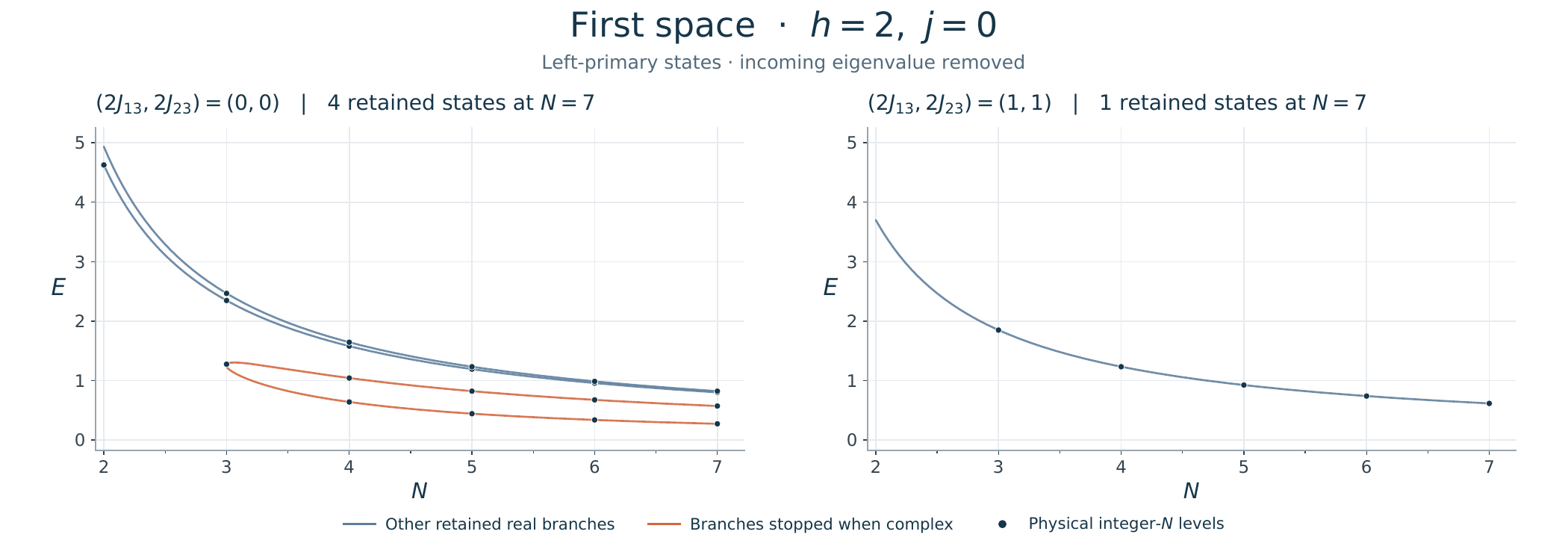}
    \caption{Following $N$ for left-primary states in the first cochain space at $h=2,j=0$, in the Cartan-weight sectors $(2J_{13},2J_{23})=(0,0)$ and $(1,1)$.}
    \label{fig:followN-h2-first-primary}
\end{figure}

\begin{figure}[H]
    \centering
    \includegraphics[width=\linewidth]{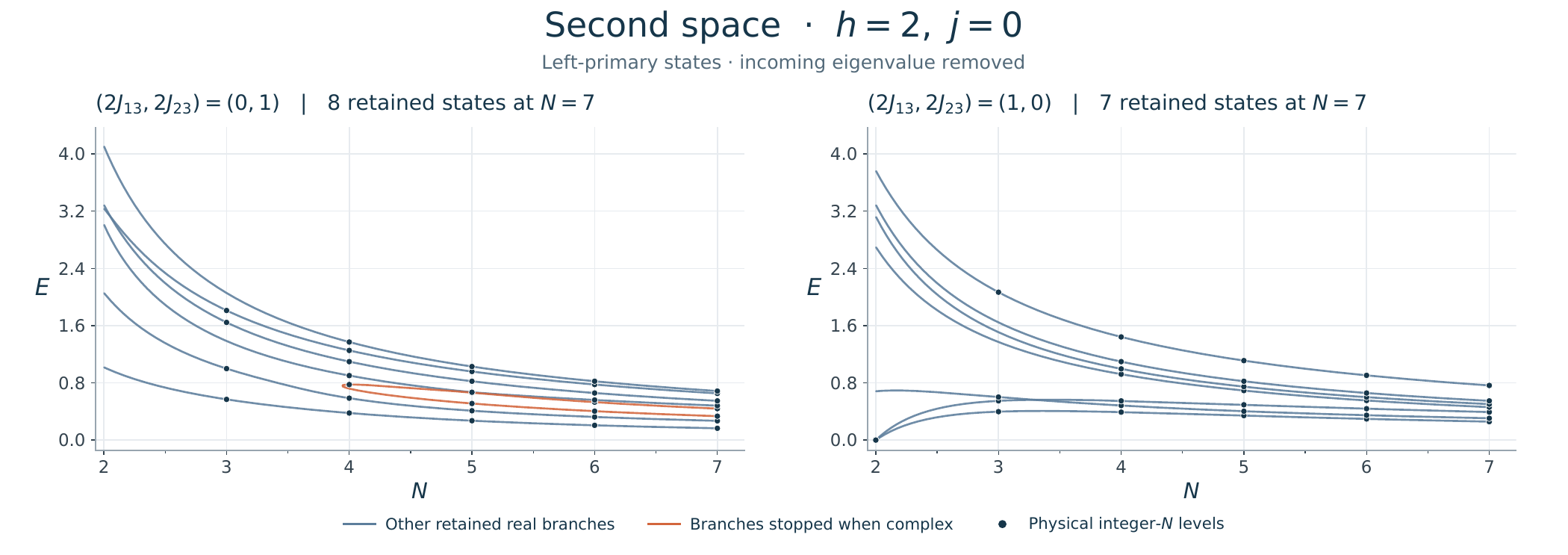}
    \caption{Following $N$ for left-primary states in the second cochain space at $h=2,j=0$ in the Cartan-weight sectors $(2J_{13},2J_{23})=(0,1)$ and $(1,0)$.}
    \label{fig:followN-h2-second-primary}
\end{figure}

\begin{figure}[H]
    \centering
    \includegraphics[width=\linewidth]{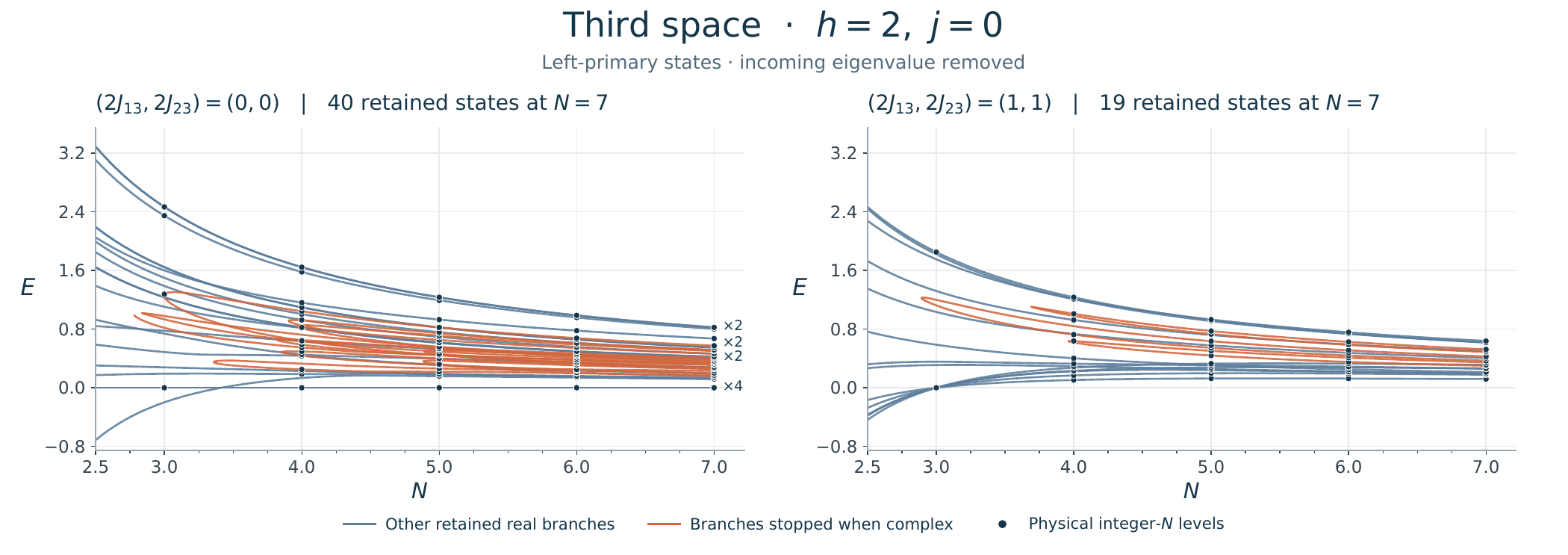}
    \caption{Following $N$ for left-primary states in the third cochain space at $h=2,j=0$ in the Cartan-weight sectors $(2J_{13},2J_{23})=(0,0)$ and $(1,1)$.}
    \label{fig:followN-h2-third-primary}
\end{figure}

\begin{figure}[H]
  \centering
  \includegraphics[width=\linewidth]{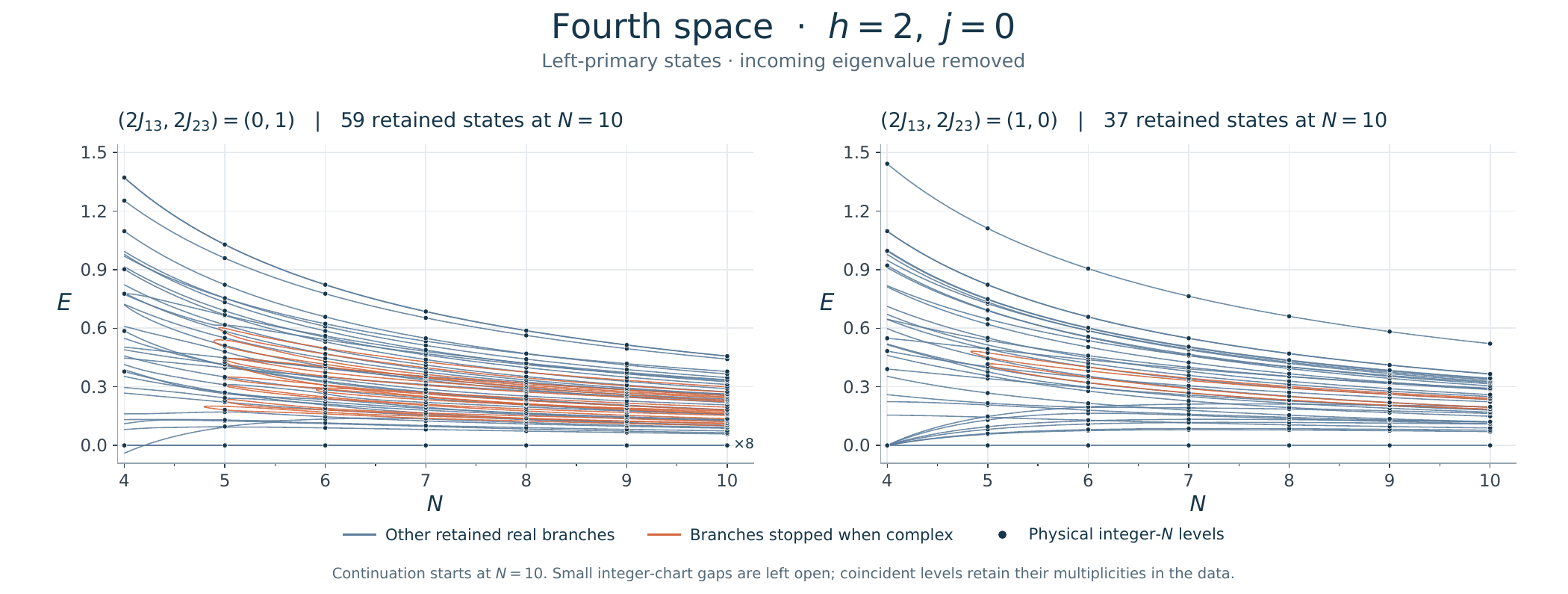}
  \caption{Following $N$ for left-primary states in the fourth cochain space at $h=2,j=0$ in the Cartan-weight sectors $(2J_{13},2J_{23})=(0,1)$ and $(1,0)$.}
  \label{fig:followN-h2-fourth-primary}
\end{figure}

Figures~\ref{fig:followN-h2-first-primary}--\ref{fig:followN-h2-fourth-primary} show the first four cochain spaces of equation (\ref{eqn:supercharge_cochain_complex}) at $h=2,j=0$. Orange curves denote eigenvalues that become complex over some range of $N$, and dots denote states in the physical Hilbert space at integer $N$. Similar to the features identified in \cite{Budzik:2023vtr}, some eigenvalues of the analytically continued Hamiltonian can become negative or complex over a range of $N$. It's not violating the unitarity of our physical theories at integer $N$, since at integer $N$ these states lie in the kernel of the Gram matrix ${\bf G}(N)$. We further provide the following $N$ plots of the fifth to the eighth cochain space in the appendix \ref{Appendix:Extra_FollowingN}.

From these numerical plots, we encountered three qualitatively different types of trajectories: 
\begin{itemize}
\item States have persistent zero energy for all $N$. 
\item States have zero energy at one $N$ and have non-zero energy for the rest.
\item States have non zero energy for all $N$.
\end{itemize}
The first two types of trajectories motivate our classification of BPS states into monotone states and fortuitous states in the next section. 

\section{Monotone and Fortuitous states}

\subsection{Monotone and fortuitous subspaces from following $N$}\label{sec_mon_fortuitous}

To consider how the spectrum changes as a function of $N$, it's useful to consider the characteristic polynomial $\det(\lambda\, I-\widetilde {\bf H}(N))$. The $N$ dependence of the matrix elements of $\widetilde {\bf H}(N)$ has been discussed in appendix \ref{appendix:NdependenceofH}. For the convenience of discussion, we introduce 
\ie
\widetilde {\bf H}(N)=\frac{{\bf h}(N)}{N(N-1)}
\fe
The key point is that the matrix components of ${\bf h}(N)$ are polynomials in $N$ with degrees at most equal to $2$. The characteristic polynomial of ${\bf h}(N)$ hence is a polynomial of the $N$. It typically factorizes and takes the following form:
\ie
\det(\lambda I- {\bf h}(N))=\lambda^{M} p(\lambda,N)
\fe
where $p(\lambda,N)$ is a polynomial in both $\lambda$ and $N$, with $p(0,N)$ is a non-zero polynomial in $N$, and $M$ is a non-negative integer. It follows that there exist a finite large enough $N_{\rm stab}$ such that the zero eigenspace of $\widetilde {\bf H}(N)$ stabilizes with dimension $M$ corresponding to the $M$ zero-roots. Since ${\bf h}(N)$ is a polynomial matrix in $N$, these roots can be trivially analytically continued to $M$ zero-roots at $N<N_{\textrm{stab}}$. We define the stable subspace $\widetilde V_{\rm stab}(N)$ by analytically continuing the $M$ dimensional zero eigenspace of $\widetilde{\bf{H}}(N)$ at generic $N$.

We define the monotone subspace as the image of $\widetilde V_{\textrm{stab}}(N)$ under $\pi_N$
\be\label{eqn:mon_space}
V_{\textrm{mon},N}:=\frac{\widetilde  V_{\textrm{stab}}(N)}{\textrm{ker} ({\bf G}(N))\cap \widetilde  V_{\textrm{stab}}(N)}\subset V_N.
\ee
The fortuitous space is defined as the orthogonal complement of the monotone subspace with respect to the inner product \eqref{eqn:GramG}, i.e.
\be
V_{\textrm{for},N}=\textrm{ker} H_N\cap V_{\textrm{mon},N}^\perp .
\ee

\subsection{Monotone and multi-gravitons}
The analysis of section \ref{subsection:following_eigenvalue} and section \ref{sec_mon_fortuitous} implies that the monotone degeneracies in a fixed charge sector $(h,j,\tilde{j})$ stabilize to an $N$ independent constant as $N$ increases. In this section, we explore the relationship between this constant and the degeneracy of multi-gravitons from the analysis of KK reduction in supergravity\cite{Deger:1998nm,deBoer:1998kjm}.  

Here we briefly review the counting of multi-gravitons. Single gravitons are represented by the left-moving ${\rm SU}(1,1|2)$ descendants of the single cycle $\frac12$-BPS states. The ${\rm SU}(1,1|2)$ descendants of a primary state are counted by the ${\rm SU}(1,1|2)$ character. In the NS sector and weighted by $(-1)^F$, it is given by
\ie\label{eqn:NS_global_character}
\hat\chi_j
&=\frac{q^{j-\frac k4}}{(1-q)(y-y^{-1})}\left[(y^{2j+1}-y^{-2j-1})-2q^{\frac12}(y^{2j}-y^{-2j})+q(y^{2j-1}-y^{-(2j-1)})\right]\,.
\fe
Summing over the characters for all the single-cycle $\frac12$-BPS states in the Clifford module, we find the single graviton partition function:
\ie
z^{\text{single-grav}}(p,q,y,\bar q,\bar y)=\sum_{k=1}^\infty p^k \left(\hat \chi_{\frac{k+1}2}(q,y)-2\hat\chi_{\frac{k}{2}}(q,y)+\hat\chi_{\frac{k-1}{2}}(q,y)\right)\bar q^{\frac{k-2}{4}} \bar y^{k-1} \left(1-\bar q^{\frac12} \bar y\right)^2 \,,
\fe
where we introduce a fugacity $p$ for the length of the cycles. The multi-graviton partition function is given by the plethystic exponential
\ie
{\cal Z}^{\text{multi-grav}}(p,q,\bar q,y,\bar y)=\exp\left[\sum^\infty_{r=1}\frac1r z^{\text{single-grav}}(p^r,q^r,y^r,\bar q^r,\bar y^r)\right]\,.
\fe
Further, by doing a series expansion of $\mathcal{Z}$ in terms of $p,q,y,\bar{y},\bar{q}$, we can read off the degeneracy of the multi-gravitons:
\be
{\cal Z}^{\text{multi-grav}}(p,q,\bar q,y,\bar y)=\sum_{i,j,k,l,m} d(i,j,k,l,m) p^i q^j y^k \bar{q}^l \bar{y}^m
\ee
The numerical power of $p$ represents the total length of the cycles contributing. We find that, after removing the $N$ dependent NS vacuum shift, for fixed power of $q^j,y^k,\bar{q}^l,\bar{y}^m$, the degeneracy $d(i,j,k,l,m)$ stabilizes to an $N$ independent constant as $i$ increases. That number is interpreted as the degeneracy of the multi-gravitons within the charge sector $(q^j,y^k,\bar{q}^l,\bar{y}^m)$. We present numerical evidences supporting the stabilization observation in \ref{appendix:multigrav_stab}. An analytical proof could be made along the lines of the argument that we made for the stabilization of the orbifold states in section \ref{sec:Analytically_continue_N}. 

Following from \eqref{eqn:mon_space}, the monotone subspace $ V_{{\rm mon},N}$ stabilizes to the stable subspace $\widetilde V_{\rm stab}(N)$ at $N>N_{\rm stab}$. We find numerical evidence, listed in \ref{appendix:multigrav_mon}, supporting the following conjecture:
\begin{conj}[Monotone Stabilization]\label{conj:monotone_stab}
At fixed quantum numbers $(h,j,\tilde{j})$, the stable subspace $\widetilde V_{stab}(N)$ at large $N$ is isomorphic to the space of multi-graviton states. 
\end{conj}
However, the naive application of the stringy exclusion principle, which selects states with total occupied cycle length $t\leq N$, to multi-graviton states does not reproduce the monotone degeneracy at finite $N$. As a demonstration, we compare the multi-graviton degeneracy with total occupied cycle length $t\leq N$ with the monotone degeneracies in the longest cochain complex at $h=2,j=0,\tilde{j}=1$:
\begin{table}[H]
    \centering
    \renewcommand{\arraystretch}{1.2}
    \begin{tabular}{c@{\qquad}c@{\qquad}c}
        \hline
        $N$ & Multi-gravitons with $t \leq N$ & Monotones \\
        \hline
        $2$      & 38  & 60  \\
        $3$      & 180 & 310 \\
        $4$      & 345 & 403 \\
        $5$      & 412 & 418 \\
        $\geq 6$ & 419 & 419 \\
        \hline
    \end{tabular}
    \caption{Multi-graviton and monotone degeneracies.}
    \label{tab:gravitons-monotones}
\end{table}
The discrepancy between the two degeneracies can become large at higher conformal dimensions. More comparisons can be found in appendix \ref{appendix:multigrav_mon}. The reason of this mismatch can be explained as follows. At large $N$, because of large $N$ factorization, the multi-graviton state take the form of products of single graviton wavefunctions. The large-$N$ multi-graviton wavefunction in general is not an eigenstate of the Hamiltonian at finite $N$. However, as discussed in \ref{sec_mon_fortuitous}, states in $\widetilde{V}_{\textrm{stab}}(N)$ are of zero energies for all $N$. We find evidences that the leading term of these states in the large $N$ limit  are multi-graviton states. 

We take the simplest example to demonstrate the point in last paragraph. At $h=1,j=0,\tilde{j}=0$, the following descendant of vacuum
\be
\ket{\Psi_N}=\frac{1}{N}(\sum_i \psi_{i,-\frac12}^+)(\sum_j \psi_{j,-\frac12}^-)\ket{0}=\sqrt{1-\frac{1}{N}}|\textrm{grav}_N\rangle+\frac{1}{\sqrt{N}}|\textrm{diag}_N\rangle,
\ee
is a monotone state where 
\be
|\textrm{grav}_N\rangle=\frac{1}{\sqrt{N(N-1)}}\sum_{i\ne j}\psi_{i,-\frac12}^+\psi_{j,-\frac12}^-|0\rangle,
\qquad
|\textrm{diag}_N\rangle=\frac{1}{\sqrt N}\sum_i\psi_{i,-\frac12}^+\psi_{i,-\frac12}^-|0\rangle .
\ee
$\ket{\Psi_N}$ contains two terms. In the large $N$ limit, the first term $\sqrt{1-\frac{1}{N}}|\textrm{grav}_N\rangle$ dominates. As the name suggests, $|\textrm{grav}_N\rangle$ is a two-graviton wavefunction at large $N$. The occupied cycle length of this two-graviton state is $2$, while the finite-$N$ completion includes a correction of occupied cycle length $1$. Although the first term is excluded by the stringy exclusion principle at $N=1$, the second term survives under stringy exclusion principle.  

\subsection{Fortuity and massive strings}
Fortuity at $N=2$ has been extensively studied in \cite{Chang:2025wgo,Hughes:2026par}. As a toy example, we comment on the connection of fortuity with massive strings at $h=2,j=0$. 

The simplest fortuitous states at $h=2,j=0$ are the states transforming under the largest $SU(2)_a\times SU(2)_b$ representation as discussed in \cite{Chang:2025wgo}. The Hamiltonian in this sector takes the form
\be
\tilde{\bf H}(N)=\frac{\pi^2(N-2)}{3N(N-1)}  I_{20},
\ee 
where $I_{20}$ denotes a $20\times 20$ identity matrix, which is the size of the representation $(\frac{3}{2},2)$.

Taking the large $N$ limit, the Hamiltonian becomes 
\be
\tilde{\bf H}(N)=\frac{\pi^2}{3N}  I_{20}+O(N^{-2}).
\ee
Therefore, these states are lifted at leading order in the planar limit.\footnote{To get sensible results at the planar limit, the perturbation coupling needs to be scaled properly, as discussed in \cite{Pakman:2009zz}.} Hence they can be interpreted as massive string states. Following the eigenvalue trajectory to finite $N$ and especially at $N=2$, we find this set of states remains physical at $N=2$ and is BPS. Therefore, there is a natural interpretation that massive strings smoothly interpolate to the fortuitous BPS states. The discussions of other fortuitous states are similar but involve more complicated expressions; we omit the discussions of them here. More analytic expressions of $\widetilde{\bf{H}}(N)$ can be found in appendix \ref{appen:examples_widetilde_H}. We find all fortuitous states belong to sectors that lift at planar order.

\subsection{Distribution of monotone and fortuitous states}

Table~\ref{tab:monotone-fortuitous} shows how the $\tfrac14$-BPS primaries
are distributed along the longest cochain complex at $N=2,3,4,5,6$.
In the sectors displayed, all fortuitous primaries except one concentrate in the middle space of the cochain complex. Monotone primaries do not concentrate. Moreover, we find in general that there are many more fortuitous primary states than monotone primary states after the threshold fortuitous states start to appear. We further present the explicit monotone/fortuitous wavefunctions in \ref{appen:extra_mo_for_N3}.

\begin{table}[H]
  \centering
  \fontsize{10pt}{13pt}\selectfont
  \renewcommand{\arraystretch}{1.16}
  \setlength{\tabcolsep}{0.175em}

  \begin{tabular*}{.252\linewidth}[t]{@{\extracolsep{\fill}}ccrr@{}}
    \toprule
    \multicolumn{2}{@{}c}{\textbf{(a)}\enspace $N=2$} &
    \multicolumn{2}{c@{}}{\boldmath$\tilde{j}=\frac{1}{2}$} \\
    \cmidrule(r){1-2}\cmidrule(l){3-4}
    $h$ & $j$ & $M$ & $F$ \\
    \midrule
    $1$           & $0$           & 0 &   0 \\
    $2$           & $0$           & 0 &  26 \\
    $3$           & $0$           & 0 &  62 \\
    $4$           & $0$           & 0 & 252 \\
    $5$           & $0$           & 0 & 592 \\
    \bottomrule
  \end{tabular*}\hfill
  \begin{tabular*}{.275\linewidth}[t]{@{\extracolsep{\fill}}ccrr@{}}
    \toprule
    \multicolumn{2}{@{}c}{\textbf{(b)}\enspace $N=3$} &
    \multicolumn{2}{c@{}}{\boldmath$\tilde{j}=1$} \\
    \cmidrule(r){1-2}\cmidrule(l){3-4}
    $h$ & $j$ & $M$ & $F$ \\
    \midrule
    $1$           & $0$           & 3 &     0 \\
    $\frac{3}{2}$ & $\frac{1}{2}$ & 2 &     0 \\
    $2$           & $0$           & 3 &    60 \\
    $\frac{5}{2}$ & $\frac{1}{2}$ & 4 &   104 \\
    $3$           & $0$           & 6 &   769 \\
    $\frac{7}{2}$ & $\frac{1}{2}$ & 4 & 1,396 \\
    $4$           & $0$           & 4 & 6,243 \\
    \bottomrule
  \end{tabular*}\hfill
  \begin{tabular*}{.403\linewidth}[t]{@{\extracolsep{\fill}}ccrrrr@{}}
    \toprule
    \multicolumn{2}{@{}c}{\textbf{(c)}\enspace $N=4$} &
    \multicolumn{2}{c}{$\tilde{j}=1$} &
    \multicolumn{2}{c@{}}{\boldmath$\tilde{j}=\frac{3}{2}$} \\
    \cmidrule(r){1-2}\cmidrule(lr){3-4}\cmidrule(l){5-6}
    $h$ & $j$ & $M$ & $F$ & $M$ & $F$ \\
    \midrule
    $1$           & $0$           & 3 & 0 &  4 &     0 \\
    $\frac{3}{2}$ & $\frac{1}{2}$ & 4 & 0 & 10 &     0 \\
    $2$           & $0$           & 4 & 0 & 20 &    68 \\
    $2$           & $1$           & 4 & 0 & 12 &     0 \\
    $\frac{5}{2}$ & $\frac{1}{2}$ & 6 & 0 & 46 &   332 \\
    $3$           & $0$           & 6 & 0 & 52 & 2,950 \\
    $3$           & $1$           & 3 & 0 & 40 &   526 \\
    $\frac{7}{2}$ & $\frac{1}{2}$ & 6 & 0 & 93 & 11,165 \\
    $4$           & $0$           & 5 & \textcolor{red}{1} & 90 & 52,870 \\
    \bottomrule
  \end{tabular*}

  \par\vspace{0.70em}

  \begin{tabular*}{.445\linewidth}[t]{@{\extracolsep{\fill}}ccrrrrrr@{}}
    \toprule
    \multicolumn{2}{@{}c}{\textbf{(d)}\enspace $N=5$} &
    \multicolumn{2}{c}{$\tilde{j}=1$} &
    \multicolumn{2}{c}{$\tilde{j}=\frac{3}{2}$} &
    \multicolumn{2}{c@{}}{\boldmath$\tilde{j}=2$} \\
    \cmidrule(r){1-2}\cmidrule(lr){3-4}\cmidrule(lr){5-6}\cmidrule(l){7-8}
    $h$ & $j$ & $M$ & $F$ & $M$ & $F$ & $M$ & $F$ \\
    \midrule
    $1$           & $0$           & 3 & 0 &  4 & 0 &   4 &   0 \\
    $\frac{3}{2}$ & $\frac{1}{2}$ & 4 & 0 & 15 & 0 &  20 &   0 \\
    $2$           & $0$           & 4 & 0 & 22 & 0 &  51 &  60 \\
    $2$           & $1$           & 4 & 0 & 24 & 0 &  42 &   0 \\
    $\frac{5}{2}$ & $\frac{1}{2}$ & 6 & 0 & 54 & 0 & 156 & 498 \\
    $\frac{5}{2}$ & $\frac{3}{2}$ & 2 & 0 & 19 & 0 &  40 &   0 \\
    $3$           & $0$           & 6 & 0 &  54 & 0 & 230 & 5,971 \\
    $3$           & $1$           & 4 & 0 &  66 & 0 & 256 & 1,656 \\
    $4$           & $0$           & 5 & 0 & 94 & 0 &   &   \\
    \bottomrule
  \end{tabular*}\hfill
  \begin{tabular*}{.520\linewidth}[t]{@{\extracolsep{\fill}}ccrrrrrrrr@{}}
    \toprule
    \multicolumn{2}{@{}c}{\textbf{(e)}\enspace $N=6$} &
    \multicolumn{2}{c}{$\tilde{j}=1$} &
    \multicolumn{2}{c}{$\tilde{j}=\frac{3}{2}$} &
    \multicolumn{2}{c}{$\tilde{j}=2$} &
    \multicolumn{2}{c@{}}{\boldmath$\tilde{j}=\frac{5}{2}$} \\
    \cmidrule(r){1-2}\cmidrule(lr){3-4}\cmidrule(lr){5-6}\cmidrule(lr){7-8}\cmidrule(l){9-10}
    $h$ & $j$ & $M$ & $F$ & $M$ & $F$ & $M$ & $F$ & $M$ & $F$ \\
    \midrule
    $1$           & $0$           &   3 &   0 &   4 &   0 &   4 &   0 &   2 &   0 \\
    $\frac{3}{2}$ & $\frac{1}{2}$ &   4 &   0 &  15 &   0 &  26 &   0 &  21 &   0 \\
    $2$           & $0$           &   4 &   0 &  22 &   0 &  56 &   0 &  70 &  26 \\
    $2$           & $1$           &   4 &   0 &  26 &   0 &  67 &   0 &  78 &   0 \\
    $\frac{5}{2}$ & $\frac{1}{2}$ &   6 &   0 &  55 &   0 & 186 &   0 & 334 & 476 \\
    $\frac{5}{2}$ & $\frac{3}{2}$ &   2 &   0 &  26 &   0 &  98 &   0 & 143 &   0 \\
    $3$           & $0$           &   6 &   0 &  54 &   0 & 245 & 0 & 624 & 7,850 \\
    $3$           & $1$           &   4 &   0 &  70 &   0 & 351 & 0 & 798 & 2,654 \\
    $3$           & $2$           &   0 &   0 &  14 &   0 & 74 & 0 & 126 & 0 \\
    \bottomrule
  \end{tabular*}

  \caption{Monotone ($M$) and fortuitous ($F$) $\frac{1}{4}$-BPS primary counts at fixed
    $(h,j,\tilde{j})$. We omit $\tilde{j}=0$ for all $N$ and
    $\tilde{j}=\tfrac12$ for $N\geq 3$, where all $\frac{1}{4}$-BPS states are descendants of $\frac12$-BPS states.}
  \label{tab:monotone-fortuitous}
\end{table}

\section{Conclusion}
In this paper, we analytically continued the Hamiltonian in the D1D5 system as a function of $N$. The zero eigenspace of the analytically continued Hamiltonian $\widetilde{\bf H}(N)$ stabilizes at $N>N_{\textrm{stab}}$. Using this information, we further classify the BPS states of the physical Hamiltonian into two classes. Monotone states are inherited from the stabilized zero eigenspace. Fortuitous states are the orthogonal complement of the monotone subspace. The following $N$ prescription smoothly interpolates the fortuitous states at small $N$ to massive string states at large $N$. Here we briefly summarize the distribution of states in the fortuitous space and the monotone space. 

We focused on the longest cochain complex throughout this paper. All fortuitous states except one concentrate in the middle space in the supercharge cochain complex, satisfying the R-charge concentration conjecture\cite{Chang:2024lxt,Chang:2025wgo}. The first fortuitous states at $2\leq N\leq 6$ appear at $h=2,j=0$. Their degeneracies,  $26,60,68,60,26$
respectively, exhibit a symmetry under $N\leftrightarrow 8-N$,
suggesting a possible duality interpretation reminiscent of
the U-duality invariant index formula discussed in
\cite{Maldacena:1999bp}.  The first fortuitous states in $N=7,8$ appear at $h=\frac{5}{2},j=\frac{1}{2}$, suggesting fortuitous states can only appear at $h\geq \frac{N}{4}+1/2$. This bound coincides with the de Boer bound for the $K3$ compactification\cite{deBoer:1998us}.
It's also interesting to note that the dimension of the fortuitous space agrees with the definition for the fortuity discussed in \cite{Chang:2025wgo} at least for the second space of the cochain complex. 

Along the longest cochain complex, all monotones in the first and second spaces are the descendants of $\frac{1}{2}$-BPS states. The first $\frac{1}{4}$-BPS monotone primary states appear in the third space; see also the discussion of \cite{Bintanja:2026uwk}.  We also provide numerical evidence supporting the degeneracy of monotone states stabilizes to the degeneracy of multi-graviton states counted at large $N$ as $N$ increases.

We conclude with a partial list of open questions:
\begin{itemize}
    \item It would be interesting to numerically further test the R-charge concentration conjecture at larger $N$ and higher $h$. An alternative approach is to pursue this idea along the line of the BPS bootstrap \cite{Chen:2026brc}. As in $\mathcal{N}=4$ SYM, we expect the difficulty of the bootstrap approach lies in how to distinguish fortuitous states and monotone states. 
    \item It would be interesting to study the statistics of fortuitous/monotone states along the line of BPS chaos \cite{Chen:2024oqv,Chen:2026vml}, and chiral algebra \cite{Belin:2026vfd}. We expect the existence of integrable structures in certain $SU(2)_a\times SU(2)_b$ sectors of fortuitous states because of the interplay between large global symmetry representation and fortuity\cite{Chen:2025sum,Chang:2025wgo}.  It would be interesting to have a holographic understanding of this. 
    \item It would be interesting to make contact between the fortuity and the finite-$N$ gravitational path integral \cite{Lee:2025veh,Lee:2026xzq}. 
    \item Various supergravity solutions have been identified; see for example a review of \cite{Bena:2007kg}. It would be interesting to see if the microstates of these solutions fall into the classification of fortuitous states and define suitable criteria to distinguish them.  
    \item The D1D5 system is rich with dualities; it would be interesting to study if the notion of fortuity is duality invariant along the line of \cite{Chang:2025mqp,Choi:2025bhi,Budzik:2025zvu}. It would be interesting to identify examples of fortuitous states that are first-order supercharge protected but not by higher-order supercharges along the lines of $\mathcal{N}=4$ SYM.
\end{itemize}

\section*{Acknowledgements} 
We are extremely grateful to Yiming Chen for discussions at various stages of this project. We would also like to thank Iosif Bena, Nathan Benjamin, Matthias Gaberdiel, Bin Guo,  Marcel Hughes, James Inglis, Ho Tat Lam, Ji Hoon Lee, Wei Li, Conghuan Luo, 
Rodolfo Russo, Masaki Shigemori, Nick Warner, and Zhenbin Yang for helpful discussions. Part of this work was presented at the Black-Hole Microstructure VIII conference by HZ. CC is supported by NSFC Grant No. 12575075 and Beijing Natural Science Foundation No. JR26001. 

\appendix

\section{Analytically continue the supercharge action}
Similarly to \eqref{eqn:H_N-on-basis} and \eqref{eqn:H_N-physical}, the (first-order) deformed supercharge $Q_N$ action on $V_N$ for $N\ge N_0$ has a matrix representation $\widetilde {\bf Q}(N)$ 
\ie
Q_N\ket{{\bf e}_i}=\sum_j\ket{{\bf e}_j}\widetilde {\bf Q}_{ji}(N)\,.
\fe
where the matrix elements are again functions of $N$ and can be analytically continued to real values of $N$. 
Similarly to the last section, we define the supercharge $\widetilde Q_N$ action on the covering space $\widetilde V$, 
\ie
\widetilde{Q}_N\ket{{\bf e}_i}=\sum_j\ket{{\bf e}_j}\widetilde {\bf Q}_{ji}(N)\quad \text{for}~N\in\mathbb{R}\setminus\{0,1\}\,.
\fe
As discussed in \ref{appendix:NdependenceofH}, $\tilde{Q}_N$ preserves the null space of the gram matrix. The $Q_N$ action on the quotient space $V_N$ for $N<N_0$ is defined by
\ie\label{eqn:Q_N-physical}
Q_N\,[\ket{{\bf e}_i}]:= \sum_j[ \ket{{\bf e}_j}]\widetilde {\bf Q}_{ji}(N).
\fe
The nilpotency of $Q_N$ for $N\ge N_0$ implies the nilpotency of $\widetilde {\bf Q}(N)$ and $\widetilde Q_N$, and also the nilpotency of $Q_N$ on the quotient space $V_N$ for $N<N_0$. As discussed in Appendix~\ref{appendix:NdependenceofH}, up to an overall factor $N^{-\frac12}(N-1)^{-\frac12}$, the entries of the matrix $\widetilde {\bf Q}(N)$ are polynomials in $N$. 

Similar to \eqref{eqn:H_pi_comm}, we find
\ie
Q_N\pi_N = \pi_N \widetilde Q_N\,.
\fe
Note that this statement is different from a similar statement in \cite{Chang:2025rqy}. There, one define the quotient map $\pi_{N,N+1}:\,V_{N+1}\to V_N$ with kernel $\ker {\bf G}(N) / \ker {\bf G}(N+1)$ and find
\ie
Q_N\pi_{N,N+1}\neq \pi_{N,N+1} Q_{N+1}\,.
\fe
In the K3 D1-D5 CFT, \cite{Giusto:2026rpl} proposes to replace $\pi_{N,N+1}$ by a surjective map $\Pi:\,V_{N+1}\to V_{N}$ that satisfies $Q_N\Pi= \Pi Q_{N+1}$, but does not respect the quotient structure of $V_N$.

Let $\widetilde Q^\dagger_N$ be the Hermitian conjugate of $\widetilde Q_N$ with respect to the inner product \eqref{eqn:GramG}.\footnote{More explicitly, we have \ie
\langle{\bf e}_i| \widetilde Q^\dagger_N \ket{{\bf e}_j}=(\langle{\bf e}_j| \widetilde Q_N \ket{{\bf e}_i})^* = \left(\sum_k{\bf G}_{jk}(N)\widetilde{\bf Q}_{ki}(N)\right)^*=\sum_k\widetilde{\bf Q}^\dagger_{ik}(N){\bf G}_{kj}(N)\,.
\fe}
The $\widetilde Q^\dagger_N$ action on the covering space $\widetilde V$ is given by
\ie
\widetilde Q^\dagger_N \ket{{\bf e}_i}&=\sum_k\ket{{\bf e}_k}\widetilde {\bf Q}^\sharp_{ki} (N)\,\quad\text{for}~N\in\mathbb{R}\setminus\{0,1\}\,.
\\
\widetilde {\bf Q}^\sharp (N)&:={\bf G}^{-1}(N)\widetilde {\bf Q}^\dagger(N){\bf G}(N)
\fe
Since the Gram matrix ${\bf G}(N)$ degenerates at integer $N<N_0$, the $\widetilde Q^\dagger_N$ action might diverge there. However, as discussed in Appendix~\ref{appendix:NdependenceofH}, we find that $\widetilde {\bf Q}^\sharp (N)$ has a smooth analytic continuation to integer $N<N_0$. Both $\tilde{\bf{Q}}$ and $\widetilde {\bf Q}^\sharp (N)$ preserve the null space of the Gram matrix, hence induce a well-defined operator on the quotient space. The nilpotency of $\widetilde Q^\dagger_N$ follows from that of $\widetilde{\bf Q}^\dagger(N)$.  The supersymmetric algebra $\widetilde H_N = \{\widetilde Q_N,\widetilde Q^\dagger_N\}$ gives
\ie
\widetilde{\bf H}(N)=\widetilde {\bf Q}(N)\widetilde {\bf Q}^\sharp (N)+\widetilde {\bf Q}^\sharp (N)\widetilde {\bf Q}(N)\,.\stepcounter{footnote}\hyperlink{fn:total-dimension}{\footnotemark[\value{footnote}]}
\fe
\footnotetext[\value{footnote}]{\hypertarget{fn:total-dimension}{}Because of locality, the right-moving anomalous dimension equals the left-moving anomalous dimension, hence the total anomalous dimension is $2\widetilde{\bf H}(N)$.}
Consider a vector $\ket v\in\widetilde V$, we have
\ie
\bra{v}\widetilde H_N\ket{v}=\|\widetilde Q_N\ket v\|^2+\|\widetilde Q_N^\dagger\ket v\|^2\,.
\fe
When real $N\ge N_0$, the Gram matrix ${\bf G}(N)$ is positive-definite. Hence, by the standard Hodge argument, the kernel of $H_N$ is isomorphic to the $\widetilde Q_N$-cohomology. 

The fact that the projection map $\pi_N$ commutes with the supercharge $\tilde{Q}_N$ leads to a natural notion of cohomology along the line of \cite{Chang:2024zqi}. Denote the space of the cohomology class $\tilde{Q}_N$ in the covering space as $\tilde{H}_{N}^{coho}$. The space of monotone cohomologies lies in the image of $\pi_N$ on $\tilde{H}_{N}^{coho}$. A persistent zero mode is inherited from the generic kernel. However, the covering space cohomology evaluated at a special $N$ can gain additional classes in principle. It's therefore not guaranteed that the definitions of the monotone space agrees with the space of monotone cohomologies. However, our numerical exploration supports the agreement up to the quantum numbers explored in Table \ref{tab:monotone-fortuitous}.

\section{$N$ dependence of the primary constraints }\label{appendix:Ndependence_Primay}
At integer $N$, Hamiltonian $H_N$ commutes with the left-moving contracted large $\mathcal{N}=(4,4)$ algebra. We analytically continue the left-moving contracted large $\mathcal{N}=(4,4)$ algebra to non-integer $N$ and demonstrate that the analytically continued $\widetilde{\bf H}(N)$ commutes with the analytically continued $\mathcal{N}=(4,4)$ algebra.

We proceed with the analytic continuation of virasoro constraints as an example; other modes proceed similarly. The positive virasoro modes $L_n$ has a matrix representation in basis $\ket{e_i}$
\be
L_n\ket{e_i^{(h)}}=\ket{e_j^{(h-n)}}(\widetilde{\bf L}_n)_{ji}(N)
\ee
At integer $N$, Hamiltonian $H_N$ commutes with the primary algebra
\be
H_{N}L_n \ket{e_i} = L_n H_{N} \ket{e_i}.
\ee
Inserting a complete basis to this equation
\be
\bra{e'_k}H_{N}\ket{e'_j}(G^{'-1})_{jj}\bra{e'_j}L_n \ket{e_i} =\bra{e'_k} L_n \ket{e_j}(G^{-1})_{jj}\bra{e_j}H_{N} \ket{e_i}
\ee
which is equivalent to the matrix representation
\be
\widetilde{\bf H}_{h-n}(N) \widetilde{\bf L}_n(N)=\widetilde{\bf L}_n(N)\widetilde{\bf H}_{h}(N) 
\ee

For our purpose, we discuss the normalization of states with non-trivial excitations occupying cycles of total length $L$ while the trivial cycles are of length $(N-L)$. For a given cycle representative, the stabilizer of $S_N$ on this representative has size $(N-L)!s_i$. $S_N$ acts on this representative contains $\frac{N!}{(N-L)! s_i}$
distinct states. We further label each representative with an extra index subscript $\alpha$. 

The $S_N$ orbit size is zero when $N<L$ and we focus on the case when $N\geq L$ first. We take the following normalization:
\bea\label{eqn:normalized_state}
&&|e_i(N)\rangle
=\frac{\sqrt{s_i}}{\sqrt{N!}}\sum_{\alpha}|x_{i,\alpha}\rangle,\crcr
&&\bra{e_i(N)}=\frac{\sqrt{s_i}}{\sqrt{N!}}\sum_{\alpha}\bra{x_{i,\alpha}},
\eea
such that $\bra{e_j(N)} \ket{e_i(N)}=\frac{1}{\Gamma(N-L_i+1)}\delta_{ij}$, with the understanding $\ket{x_{i,\alpha}}$ being unit-normed. 

\be
\langle e_j(N)|L_n|e_i(N)\rangle
=
\frac{\sqrt{s_is_j}}{N!}
\sum_{\beta}
\sum_{\alpha}
\langle y_{j,\beta}|L_n|x_{i,\alpha}\rangle.
\ee
Notice that $\sum_{\beta}
\langle y_{j,\beta}|L_n|x_{i,\alpha}\rangle$ is $ N$ independent, as $L_n$ acting on a representative $|x_{i,\alpha}\rangle$ generates $N$ independent amount of terms that can have non-trivial overlap with $\bra{y_{j,\beta}}$. We hence have:
\bea
&&\langle e_j(N)|L_n|e_i(N)\rangle
=
\frac{\sqrt{s_is_j}}{N!} \frac{N!}{\Gamma(N-L_i+1)s_i} c_{ji}\crcr
&&=c_{ji} \frac{1}{\Gamma(N-L_i+1)}
\eea
where $c_{ji}$ captures the $N$ independent factor in the first line, and we have absorbed $\sqrt{\frac{s_j}{s_i}}$ into its definition in the second line.  $L_n$ can only preserve the total cycle length or reduce the length by $1$, hence we have:
\be
\langle e_j(N)|L_n|e_i(N)\rangle
=
\begin{cases}
c_{ji}\frac{1}{\Gamma(N-L_i+1)},&L_j=L_i-1,\textrm{or}\, L_i\\
0,&\text{otherwise},
\end{cases}
\ee
Therefore
\be\label{eqn:primary_constraints_L}
(\widetilde{\bf L}_n)_{ji}=(G_{h-n}^{-1})_{jk}\langle e_k(N)|L_n|e_i(N)\rangle= c_{ji}\frac{\Gamma(N-L_j+1)}{\Gamma(N-L_i+1)},
\ee
the matrix components have the following $N$ dependence:
\be
(\widetilde{\bf L}_n)_{ji}
=
\begin{cases}
c_{ji},&L_j=L_i,\\
c_{ji}(N-L_i+1),&L_j=L_i-1,\\
0,&\text{otherwise},
\end{cases} \label{eqn:primary_constraints}
\ee

The $N$ dependence of $\widetilde{H}(N)$ is discussed in appendix \ref{appendix:NdependenceofH}. In short, its matrix elements are polynomials  in $N$ multiplied by a common factor. Hence,  entries of
\be
\widetilde{\bf H}_{h-n}(N) \widetilde{\bf L}_n(N)-\widetilde{\bf L}_n(N)\widetilde{\bf H}_{h}(N) 
\ee
are polynomials in $N$ up to a common factor. Since it's identically zero for infinitely many $N$, each polynomial therefore vanish identically. Thus the matrix representation commutes when $N$ is not an integer.

Commuting with the primary constraints on covering space does not guarantee that it contains all physical primaries after the quotient. We denote the primary constraints on the covering space by $\tilde{C}_N(N)$, and the primary constraints on the physical space by $C_N$. We give a short proof that all primaries in the physical space are obtained from the covering space construction. The action of primary constraints $\tilde{C}_N(N)$ cannot increase the occupied length $L$. Therefore, it cannot map physical states to states in the null space of the Gram matrix. Moreover, from the analysis of (\ref{eqn:primary_constraints}), $\tilde{C}_N(N)$ can not map a null state of the Gram matrix to a physical state. Therefore, at integer $N$, the primary constraints
$\tilde{C}_N(N)$ preserve both the physical space and the null space of the Gram matrix. Therefore, $\tilde{C}_N(N)$ takes the block-diagonal form. We have 
\be
\pi_N \ker(\tilde{C}_N(N))=\ker C_N
\ee

Moreover, from (\ref{eqn:primary_constraints}), every physical primaries admit a nonzero continuation to the covering space primaries. Suppose the following wavefunction
\be
|v\rangle=\sum_{L_i\leq n}v_i|e_i\rangle
\ee
is a physical primary at $N=n$. Define the following state in the covering space:
\be
|v(N)\rangle=
\frac{1}{\Gamma(N-n+1)}
\sum_{L_i\le n}
\frac{\Gamma(N-L_i+1)}{\Gamma(n-L_i+1)}
\,v_i|e_i\rangle.
\ee
This state satisfy the primary constraints in the covering space at generic $N$ if $\ket{v}$ does at $N=n$. Hence restricting the covering Hamiltonian to primaries at generic $N$ and then analytically continues to physical $N$ captures the physical primaries. 

We would emphasize that although every physical primary admits a regular continuation at generic $N$, a particular choice of primaries at generic $N$ might become singular at small integer $N$. The Gram matrix quotient is always understood in the original covering space basis, where the Gram matrix is regular.

\section{$N$ dependence in $\widetilde{\bf Q}(N)$ and $\widetilde{\bf H}(N)$}\label{appendix:NdependenceofH}  
Depending on the cycle shape of initial/final states, the components of the first-order $Q$ action $\widetilde{\bf Q}_{ij}(N)$ have different $N$ dependence.

\be
\widetilde{\bf Q}(N)
=\frac{i\pi}{\sqrt{N(N-1)}}q(N), \label{eqn:bfQNdependence}
\ee
where the factor $\frac{i\pi}{\sqrt{N(N-1)}} $ comes from the deformation normalization, the right-moving integral of the deformation, and the $S_N$ factor for the deformation operator; see the explicit computation in \cite{Gaberdiel:2023lco}.

The $N$ dependence of matrix $q(N)$
acting on the normalized state \ref{eqn:normalized_state} is encoded in the $N$ dependence of 
\be\label{eqn:Qaction_Ndependence}
\sum_{\alpha}\bra{y_{j,\beta}} \sum_{a<b}q_{(ab)} \ket{x_{i,\alpha}}.
\ee
where $q_{(ab)}$ records the $N$ dependence of the deformed supercharge action after stripping off the prefactor in \ref{eqn:bfQNdependence}, and ${(ab)}$ records the information of a length 2 single cycle. The action of $q_{(ab)}$ on $\ket{x_{i,\alpha}}$ with a certain cycle shape can either split or join cycles. For fixed $\bra{y_{j,\beta}}$, when the $Q_{(ab)}$ action splits out a trivial cycle, there are \(N-L_j=N-L_i+1\) ways to split; otherwise (\ref{eqn:Qaction_Ndependence}) is $N$ independent. We find 
\be\label{eqn:qaction_Ndependence}
(q_p)_{ji}=
\begin{cases}
a_{ji},&L_j=L_i+1,\\
a_{ji},&L_j=L_i,\\
a_{ji}(N-L_i+1),&L_j=L_i-1,\\
0,&\text{otherwise}.
\end{cases}
\ee
where $a_{ij}$ are $N$ independent constants.  Similarly, the matrix representative of $\tilde{Q}_N^\dagger$ 
\be
\widetilde{\bf Q}(N)^\sharp := -\frac{i\pi}{\sqrt{N(N-1)}}  q^\sharp=-\frac{i\pi}{\sqrt{N(N-1)}}G^{-1}(N)q^\dagger(N)G(N) 
\ee
takes a similar form, component-wise,  
\be
q^\sharp_{ji} = \frac{\Gamma(N-L_j+1)}{\Gamma(N-L_i+1)}  q_{ij}^*,
\ee
Hence
\be\label{eqn:qsharg_Ndependence}
(q_p^\sharp)_{ji}=
\begin{cases}
a_{ij}^*,&L_j=L_i+1,\\
a_{ij}^*,&L_j=L_i,\\
a_{ij}^*(N-L_i+1),&L_j=L_i-1,\\
0,&\text{otherwise}.
\end{cases}
\ee
The Hamiltonian $\widetilde{\bf H}_N$ 
\be
\widetilde{\bf{H}}(N)=\frac{1}{N(N-1)}h(N)=\frac{\pi^2}{N(N-1)}
\bigl(q^\sharp q+q q^\sharp\bigr).
\ee
has the intended large-$N$ suppression.
We have the diagonal entries
\be
(q^\sharp q)_{ii}
=
\sum_{L_j=L_i+1}|a_{ji}|^2(N-L_i)
+\sum_{L_j=L_i}|a_{ji}|^2
+\sum_{L_j=L_i-1}|a_{ji}|^2(N-L_i+1).
\ee
Consequently, 
\be
\operatorname{Tr}\widetilde{\bf{H}}(N)
=\frac{\pi^2(AN+B)}{N(N-1)}
=\frac{\pi^2 A}{N}+O(N^{-2}),
\ee
where $A,B$ are $N$ independent constants. At sufficiently large $N$, the eigenvalues of $\widetilde{\bf{H}}(N)$ are non-negative, therefore, we have each eigenvalue 
\be
0\le E_a(N)\le\operatorname{Tr}\widetilde{\bf{H}}(N)=O(N^{-1}).
\ee
Since $q$ and $q^\sharp$ have at most linear $N$ dependence, $h(N)$ have at most quadratic dependence on $N$.

We finally present the proof that $\widetilde{\bf{H}}(N)$ preserves the kernel of the Gram matrix $\bf{G}(N)$. The null space is spanned by states of total occupying cycle $L>N$. From (\ref{eqn:qsharg_Ndependence}) and (\ref{eqn:qaction_Ndependence}), $(q,q^\sharp)$ can change the occupying length at most by $1$. Therefore, the possible non-zero action on null states is to act $q,q^\sharp$ on states of occupying length $L_i=N+1$ could generate states of occupying length $L_f=N$. We see from (\ref{eqn:qsharg_Ndependence}) and (\ref{eqn:qaction_Ndependence}), the coefficients of such transition are zero. Both $q,q^\sharp$ preserve the kernel of $\bf{G}(N)$. Hence $\widetilde{\bf{H}}(N)$ also preserves the kernel of $\bf{G}(N)$. 

\section{Examples of $\widetilde{\bf H}(N)$}\label{appen:examples_widetilde_H}
We define
\be 
\widetilde{\bf{H}}(N)=\frac{1}{N(N-1)}h(N)
\ee
For the simplicity of presentation, we present the matrix components of $h(N)$. As explained in \ref{subsection:following_eigenvalue}, $\widetilde{\bf{H}}(N)$ commutes with two global symmetries $SU(2)_a\times SU(2)_b$. We present $h(N)$ after restricting to the global symmetry representation. We label the $h(N)$ of the $n$-th space of cochain-complex and in Casimir sector $(a,b)$ by $h_{a,b}(N)^{(n)}$. We also omit the universal factor $\pi^2$ for simplicity of presentation. 

\subsection{$h=1,j=0$}
In the first space of equation \ref{eqn:supercharge_cochain_complex}, the orbifold $\frac{1}{4}$-BPS primary states are decomposed into a representation 
\be
(0,1)
\ee
with
\be
h^{(1)}_{(0,1)} = \frac{N}{4}
\ee
In the second space of equation \ref{eqn:supercharge_cochain_complex}, the orbifold $\frac{1}{4}$-BPS primary states are decomposed into representation s
\be
(\frac{1}{2},1)\oplus (0,\frac{1}{2})
\ee
with
\be
h^{(2)}_{(\frac{1}{2},1)} = \frac{N}{4},\qquad h^{(2)}_{(0,\frac{1}{2})}=\frac{N}{6}
\ee
The spectrum of $(0,1)$ sector in the first space propagates to the $(1/2,1)$ sector in the second space.

\subsection{$h=2,j=0$}
In the first space of equation \ref{eqn:supercharge_cochain_complex}, orbifold states are decomposed into representations 
\be
3(0,0)\oplus (0,2) \oplus (\frac{1}{2},\frac{3}{2})
\ee
For each sector, $h(N)$ takes the form
\be
 h^{(1)}_{0,0}=\frac1{64}\begin{pmatrix}
 33N-6&9N-24&-7\\-24(N-2)&48&8\\0&48(N-3)&32N-48
 \end{pmatrix},\qquad
 h^{(1)}_{0,2}=\frac N2,\qquad h^{(1)}_{1/2,3/2}=\frac{3N}{8}.
\ee

In the second space of equation \ref{eqn:supercharge_cochain_complex}, orbifold states are decomposed into $SU(2)_a\times SU(2)_b$  representations
\bea
 &&6(0,1/2)\oplus2\mathcal (0,3/2)\oplus3\mathcal (1/2,0)\oplus5(1/2,1)\oplus\crcr
 && 2(1/2,2)\oplus \mathcal (1,1/2)\oplus \mathcal (1,3/2)\oplus \mathcal (3/2,2).
\eea
We have
\be
 h_{1,1/2}(N)=N/3,\qquad h_{1,3/2}(N)=3N/8,\qquad h_{3/2,2}(N)=(N-2)/3,
 \qquad h_{0,3/2}(N)=\textrm{diag}(3N/8,5N/12).
\ee

\be
h_{1/2,2}(N)=\begin{pmatrix}
\dfrac{2N+1}{6} & -\dfrac{1}{6}\\
\dfrac{-N+1}{6} & \dfrac{3N-1}{6}
\end{pmatrix}
\ee

\be
h_{1/2,0}(N)=\begin{pmatrix}
\dfrac{21N+18}{64} & \dfrac{-3N-18}{32} & \dfrac{15}{8}\\[9pt]
\dfrac{-3N+6}{32} & \dfrac{3N+6}{16} & -\dfrac{5}{4}\\[9pt]
0 & \dfrac{-3N+9}{40} & \dfrac{2N-3}{4}
\end{pmatrix}
\ee

\be 
h_{1/2,1}(N)=\begin{pmatrix}
\dfrac{23N-24}{81} & \dfrac{-4N-24}{243} & \dfrac{2N-4}{243} & \dfrac{80}{243} & \dfrac{40}{81}\\[9pt]
\dfrac{-8N-48}{81} & \dfrac{55N+87}{243} & \dfrac{-14N+28}{243} & -\dfrac{290}{243} & \dfrac{80}{81}\\[9pt]
\dfrac{N+6}{27} & \dfrac{-7N-42}{162} & \dfrac{22N-44}{81} & \dfrac{70}{81} & -\dfrac{10}{27}\\[9pt]
0 & \dfrac{-N+3}{15} & 0 & \dfrac{3N-4}{6} & 0\\[9pt]
\dfrac{N-3}{30} & 0 & 0 & 0 & \dfrac{3N+2}{12}
\end{pmatrix}
\ee

\be
h_{0,1/2}(N)=\begin{pmatrix}
\dfrac{37N}{162} & \dfrac{-55N+120}{324} & \dfrac{20}{27} & -\dfrac{95N}{648} & -\dfrac{5N}{27} & -\dfrac{10}{27}\\[9pt]
\dfrac{-208N+1458}{10935} & \dfrac{335N+2244}{4374} & \dfrac{262}{729} & \dfrac{-310N-729}{4374} & -\dfrac{46N}{729} & -\dfrac{374}{729}\\[9pt]
\dfrac{N-3}{45} & \dfrac{13N-39}{144} & \dfrac{5N-8}{12} & \dfrac{-N+3}{36} & \dfrac{2N+3}{36} & \dfrac{1}{3}\\[9pt]
-\dfrac{64N}{10935} & \dfrac{-98N-552}{2187} & -\dfrac{368}{729} & \dfrac{457N}{2187} & -\dfrac{64N}{729} & \dfrac{184}{729}\\[9pt]
\dfrac{-N+3}{90} & \dfrac{7N-21}{72} & \dfrac{1}{6} & \dfrac{N-3}{72} & \dfrac{2N-1}{6} & \dfrac{1}{6}\\[9pt]
0 & 0 & \dfrac{11N-44}{48} & 0 & \dfrac{-N+4}{24} & \dfrac{3N+2}{16}
\end{pmatrix}.
\ee

We first discuss the eigenvalues of the second space inherited from the first space. According to the $SU(2)_a\times SU(2)_b$ representation argument, the spectrum of $(0,0)$ in the first space propagate to the $(1/2,0)$ in the second space. This is indeed true, as $h^{(1)}_{0,0}(N)$ and $h^{(2)}_{(1/2,0)}$ are related by a similarity transformation. The spectrum of the $(0,2)$ sector in the first space is propagated to the $(1/2,2)$ sector in the second space.  The spectrum of the $(1/2,3/2)$ sector in the first space is propagated to $(0,3/2), (1,3/2)$ sectors of the second space. It is easy to see that this is indeed the case. 

The first fortuitous states were observed in the second space at $h=2,j=0$. From the analytically continued Hamiltonian perspective, we can spot this by computing the determinant of the Hamiltonian as a function of $N$, as there will be emergent zero eigenvalues at special integer $N$. We find
\bea
&&\textrm{det}(h_{1/2,1}(N))=\frac{1}{52488} N^3 (N-2)(107 N -156)\crcr
&&\textrm{det}(h_{3/2,2}(N))=(N-2)/3
\eea
We see there are extra emergent zero eigenvalues at $N=2$.

We further present the Hamiltonians in the third space. We only present sectors containing the fortuitous states.

\begingroup

\footnotesize

\setlength{\arraycolsep}{2pt}

\renewcommand{\arraystretch}{0.92}

\be
\begin{gathered}
\bigl(h^{(3)}_{1/2,1/2}(N)\bigr)_{\substack{1\le i\le 14\\1\le j\le 7}}=\\[2pt]
\begin{pmatrix}
\tfrac{N+3}{8} & \tfrac{5}{8} & 0 & 0 & 0 & \tfrac{-25}{9} & \tfrac{5}{2}\\[3pt]
\tfrac{N-3}{40} & \tfrac{2N-1}{8} & 0 & 0 & 0 & 0 & 0\\[3pt]
0 & 0 & \tfrac{80N-97}{192} & \tfrac{49}{192} & \tfrac{9}{32} & \tfrac{323N-969}{4608} & \tfrac{359(N-3)}{4096}\\[3pt]
0 & 0 & \tfrac{-13}{64} & \tfrac{12N-3}{64} & \tfrac{-9}{32} & \tfrac{-323N+969}{4608} & \tfrac{359(-N+3)}{4096}\\[3pt]
0 & 0 & \tfrac{9}{128} & \tfrac{-9}{128} & \tfrac{32N-29}{192} & \tfrac{3N-9}{1024} & \tfrac{207N-621}{8192}\\[3pt]
\tfrac{-N}{144} & \tfrac{-5N}{432} & \tfrac{323}{5184} & \tfrac{-323}{5184} & \tfrac{1}{96} & \tfrac{204907N-19905}{1119744} & \tfrac{-2273N-203613}{995328}\\[3pt]
\tfrac{N}{1080} & \tfrac{N}{648} & \tfrac{931}{15552} & \tfrac{-931}{15552} & \tfrac{-13}{864} & \tfrac{-29797N+219183}{3359232} & \tfrac{794063N+35475}{2985984}\\[3pt]
\tfrac{-N+3}{360} & \tfrac{1}{72} & \tfrac{-259}{3456} & \tfrac{-125}{3456} & \tfrac{-107}{1728} & \tfrac{3625(-N+3)}{248832} & \tfrac{20581(-N+3)}{221184}\\[3pt]
\tfrac{-N}{360} & \tfrac{-N}{216} & \tfrac{-611}{10368} & \tfrac{611}{10368} & \tfrac{-121}{1728} & \tfrac{37637N-77583}{2239488} & \tfrac{-559N+106125}{1990656}\\[3pt]
\tfrac{-N}{720} & \tfrac{-N}{432} & \tfrac{143}{2592} & \tfrac{-143}{2592} & \tfrac{-1}{16} & \tfrac{-6881N+105699}{559872} & \tfrac{10147N+166935}{497664}\\[3pt]
0 & 0 & \tfrac{37}{2304} & \tfrac{-5}{2304} & \tfrac{13}{128} & \tfrac{937(-N+3)}{165888} & \tfrac{1979(N-3)}{147456}\\[3pt]
\tfrac{-N+3}{720} & \tfrac{1}{144} & \tfrac{-73}{1728} & \tfrac{-23}{1728} & \tfrac{7}{864} & \tfrac{3779(-N+3)}{124416} & \tfrac{503(-N+3)}{110592}\\[3pt]
\tfrac{N-3}{360} & \tfrac{-1}{72} & \tfrac{-409}{6912} & \tfrac{25}{6912} & \tfrac{-209}{3456} & \tfrac{24235(-N+3)}{497664} & \tfrac{4255(-N+3)}{442368}\\[3pt]
0 & 0 & \tfrac{1}{192} & \tfrac{23}{1728} & \tfrac{-13}{288} & \tfrac{937(N-3)}{373248} & \tfrac{1979(-N+3)}{331776}
\end{pmatrix}
\end{gathered}
\ee

\be
\begin{gathered}
\bigl(h^{(3)}_{1/2,1/2}(N)\bigr)_{\substack{1\le i\le 14\\8\le j\le 14}}=\\[2pt]
\begin{pmatrix}
\tfrac{-15}{4} & -4 & \tfrac{-11}{3} & 0 & 0 & \tfrac{15}{2} & 0\\[3pt]
\tfrac{3}{4} & 0 & 0 & 0 & 0 & \tfrac{-3}{2} & 0\\[3pt]
\tfrac{-435N+1536}{4096} & \tfrac{871(-N+3)}{5120} & \tfrac{857(N-3)}{30720} & \tfrac{111}{512} & \tfrac{-33N}{2048} & \tfrac{-459N+768}{2048} & \tfrac{81N-333}{2048}\\[3pt]
\tfrac{-333N+1536}{4096} & \tfrac{871(N-3)}{5120} & \tfrac{857(-N+3)}{30720} & \tfrac{-15}{512} & \tfrac{33N}{2048} & \tfrac{75N+768}{2048} & \tfrac{207N+45}{2048}\\[3pt]
\tfrac{-315N}{8192} & \tfrac{783(-N+3)}{10240} & \tfrac{1413(-N+3)}{20480} & \tfrac{351}{1024} & \tfrac{135N}{4096} & \tfrac{-243N}{4096} & \tfrac{351(-N-3)}{4096}\\[3pt]
\tfrac{11111N}{331776} & \tfrac{56737N+29469}{1244160} & \tfrac{-96479N+3875997}{7464960} & \tfrac{-937}{13824} & \tfrac{-11491N}{165888} & \tfrac{-31105N}{165888} & \tfrac{937(N+3)}{55296}\\[3pt]
\tfrac{-73577N}{995328} & \tfrac{40433N-339411}{3732480} & \tfrac{124529N+5269677}{22394880} & \tfrac{-6809}{41472} & \tfrac{11053N}{497664} & \tfrac{-2129N}{497664} & \tfrac{6809(N+3)}{165888}\\[3pt]
\tfrac{5889N+2048}{24576} & \tfrac{863(-N+3)}{55296} & \tfrac{9505(N-3)}{331776} & \tfrac{19}{3072} & \tfrac{913N}{36864} & \tfrac{-1285N+12288}{36864} & \tfrac{493N-57}{12288}\\[3pt]
\tfrac{-503N}{663552} & \tfrac{714863N-1054029}{2488320} & \tfrac{211439N-5211597}{14929920} & \tfrac{889}{27648} & \tfrac{-77N}{331776} & \tfrac{-4367N}{331776} & \tfrac{889(-N-3)}{110592}\\[3pt]
\tfrac{-2101N}{165888} & \tfrac{6301N-199383}{622080} & \tfrac{900253N-738519}{3732480} & \tfrac{-2197}{6912} & \tfrac{-1879N}{82944} & \tfrac{-829N}{82944} & \tfrac{2197(N+3)}{27648}\\[3pt]
\tfrac{-221N+2048}{49152} & \tfrac{383(-N+3)}{36864} & \tfrac{14207(-N+3)}{221184} & \tfrac{2560N-2455}{6144} & \tfrac{241N-3072}{24576} & \tfrac{91N-512}{24576} & \tfrac{-675N+2455}{8192}\\[3pt]
\tfrac{385N+4608}{36864} & \tfrac{373(-N+3)}{27648} & \tfrac{4981(-N+3)}{165888} & \tfrac{65}{1536} & \tfrac{4955N-3072}{18432} & \tfrac{-349N+1024}{6144} & \tfrac{277N-65}{2048}\\[3pt]
\tfrac{-77N+8192}{49152} & \tfrac{7969(-N+3)}{552960} & \tfrac{18337(-N+3)}{3317760} & \tfrac{73}{6144} & \tfrac{-1949N}{73728} & \tfrac{18305N-6144}{73728} & \tfrac{439N-219}{24576}\\[3pt]
\tfrac{-609N+2048}{36864} & \tfrac{383(N-3)}{82944} & \tfrac{14207(N-3)}{497664} & \tfrac{-75}{512} & \tfrac{2831N-9216}{55296} & \tfrac{421N-1536}{55296} & \tfrac{3875N+2025}{18432}
\end{pmatrix}
\end{gathered}
\ee

\be
\begin{gathered}
h^{(3)}_{1/2,3/2}(N)=\\[2pt]
\setlength{\arraycolsep}{1.5pt}
\left(\begin{array}{@{}*{12}{c}@{}}
\tfrac{3N+3}{16} & \tfrac{-15}{16} & \tfrac{3}{16} & \tfrac{15}{16} & 0 & 0 & \tfrac{45}{8} & \tfrac{-15}{4} & \tfrac{-15}{8} & 0 & \tfrac{15}{2} & 0\\[3pt]
\tfrac{-3N+3}{40} & \tfrac{3N-3}{8} & \tfrac{3}{40} & \tfrac{3}{8} & 0 & 0 & \tfrac{9}{4} & \tfrac{-3}{2} & \tfrac{-3}{4} & 0 & 3 & 0\\[3pt]
\tfrac{1}{8} & 0 & \tfrac{N+3}{8} & \tfrac{5}{8} & 0 & 0 & 0 & \tfrac{-15}{4} & 0 & 0 & \tfrac{15}{2} & 0\\[3pt]
\tfrac{N+3}{80} & \tfrac{-1}{16} & \tfrac{2N-9}{80} & \tfrac{4N-5}{16} & 0 & 0 & \tfrac{-9}{8} & 0 & \tfrac{3}{8} & 0 & 0 & 0\\[3pt]
0 & 0 & 0 & 0 & \tfrac{2N-1}{8} & \tfrac{-1}{8} & \tfrac{-9N+27}{128} & \tfrac{-15N+96}{256} & \tfrac{3N-9}{128} & \tfrac{33}{64} & \tfrac{15N+48}{128} & \tfrac{81N+99}{256}\\[3pt]
0 & 0 & 0 & 0 & \tfrac{5}{24} & \tfrac{10N-11}{24} & \tfrac{9N-27}{128} & \tfrac{-33N+96}{256} & \tfrac{-3N+9}{128} & \tfrac{-57}{64} & \tfrac{-39N+48}{128} & \tfrac{-9N-171}{256}\\[3pt]
\tfrac{N^2+N}{1080} & \tfrac{N}{216} & \tfrac{-N}{360} & \tfrac{-N}{72} & \tfrac{-1}{27} & \tfrac{1}{27} & \tfrac{5N-3}{16} & \tfrac{-N}{96} & \tfrac{N-15}{48} & \tfrac{1}{8} & \tfrac{N}{48} & \tfrac{N+3}{32}\\[3pt]
\tfrac{-N^2+2N+9}{2160} & \tfrac{-N-3}{432} & \tfrac{-N+1}{240} & \tfrac{-N+1}{144} & \tfrac{-5}{216} & \tfrac{-19}{216} & \tfrac{N-3}{32} & \tfrac{103N+32}{384} & \tfrac{13N-39}{192} & \tfrac{7}{96} & \tfrac{-N+64}{192} & \tfrac{13N+7}{128}\\[3pt]
\tfrac{-N^2-N}{1440} & \tfrac{-N}{288} & \tfrac{N}{480} & \tfrac{N}{96} & \tfrac{1}{36} & \tfrac{-1}{36} & \tfrac{-9}{16} & \tfrac{7N}{192} & \tfrac{9N-21}{32} & \tfrac{-3}{16} & \tfrac{-N}{96} & \tfrac{-3N-9}{64}\\[3pt]
0 & 0 & 0 & 0 & \tfrac{11}{288} & \tfrac{-19}{288} & 0 & \tfrac{23N+64}{1536} & \tfrac{-9N+27}{256} & \tfrac{160N-145}{384} & \tfrac{-29N+32}{768} & \tfrac{37N-145}{512}\\[3pt]
\tfrac{N^2-2N-9}{2160} & \tfrac{N+3}{432} & \tfrac{N-1}{240} & \tfrac{N-1}{144} & \tfrac{5}{216} & \tfrac{-17}{216} & \tfrac{N-3}{64} & \tfrac{-N+32}{192} & \tfrac{N-3}{96} & \tfrac{-5}{48} & \tfrac{7N-2}{24} & \tfrac{N-5}{64}\\[3pt]
0 & 0 & 0 & 0 & \tfrac{1}{24} & \tfrac{-1}{216} & 0 & \tfrac{29N-64}{1152} & \tfrac{-N+3}{64} & \tfrac{37}{288} & \tfrac{N-32}{576} & \tfrac{87N+37}{384}
\end{array}\right)
\end{gathered}
\ee

\endgroup

\be
h^{(3)}_{3/2,3/2}(N)=\frac{9(N-3)}{32},\qquad
h^{(3)}_{3/2,5/2}(N)=\frac{N-3}{3}.
\ee

\be
\begin{aligned}
\det h^{(3)}_{1/2,1/2}(N)
 &=\frac{25N^9(N-3)(N+2)(41N-80)(541N-386)^2}{2^{36}3^{14}},\\[3pt]
\det h^{(3)}_{1/2,3/2}(N)
 &=\frac{225N^9(N-3)^2(33N-64)}{2^{36}},\\[3pt]
\det h^{(3)}_{3/2,3/2}(N)&=\frac{9(N-3)}{32},\\[3pt]
\det h^{(3)}_{3/2,5/2}(N)&=\frac{N-3}{3}.
\end{aligned}
\ee

\section{Extra following $N$ plots}\label{Appendix:Extra_FollowingN}

\begin{figure}[H]
  \centering
  \includegraphics[width=\linewidth]{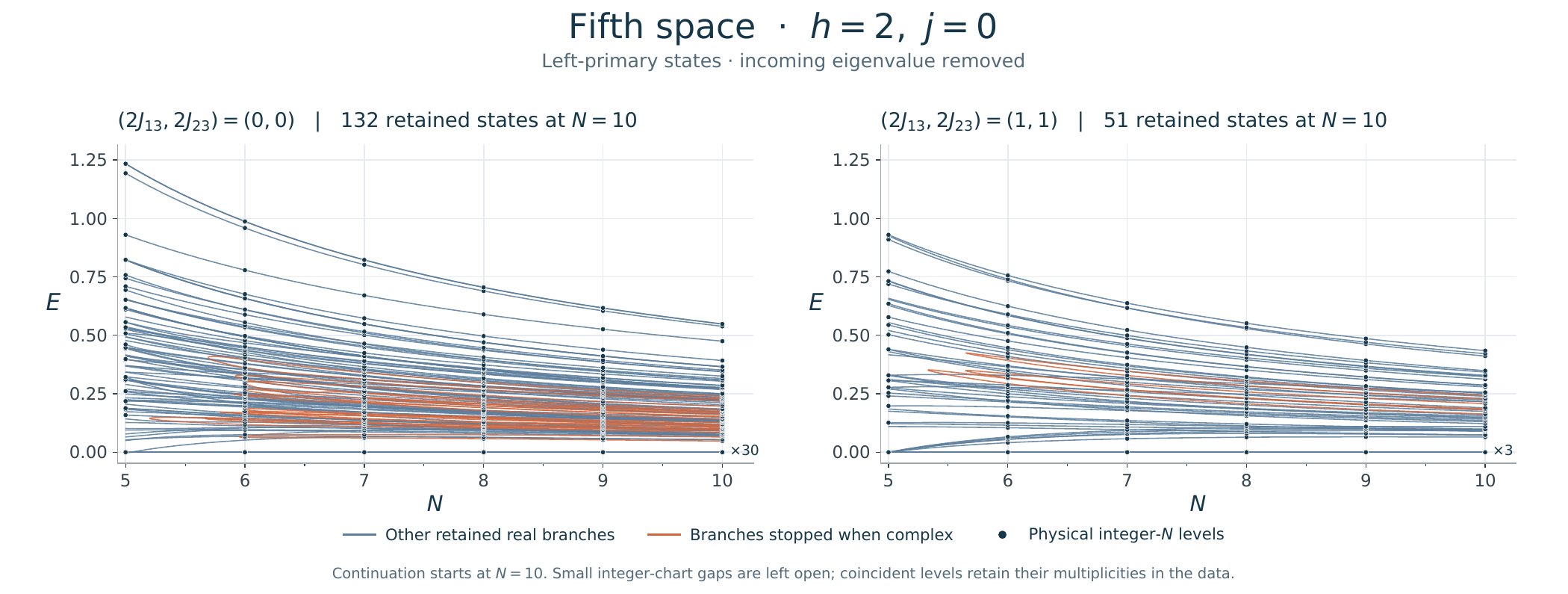}
  \caption{Following $N$ for left-primary states in the fifth cochain space at $h=2,j=0$ in the Cartan-weight sectors $(2J_{13},2J_{23})=(0,0)$ and $(1,1)$. }
  \label{fig:followN-h2-fifth-primary}
\end{figure}

\begin{figure}[H]
  \centering
  \includegraphics[width=\linewidth]{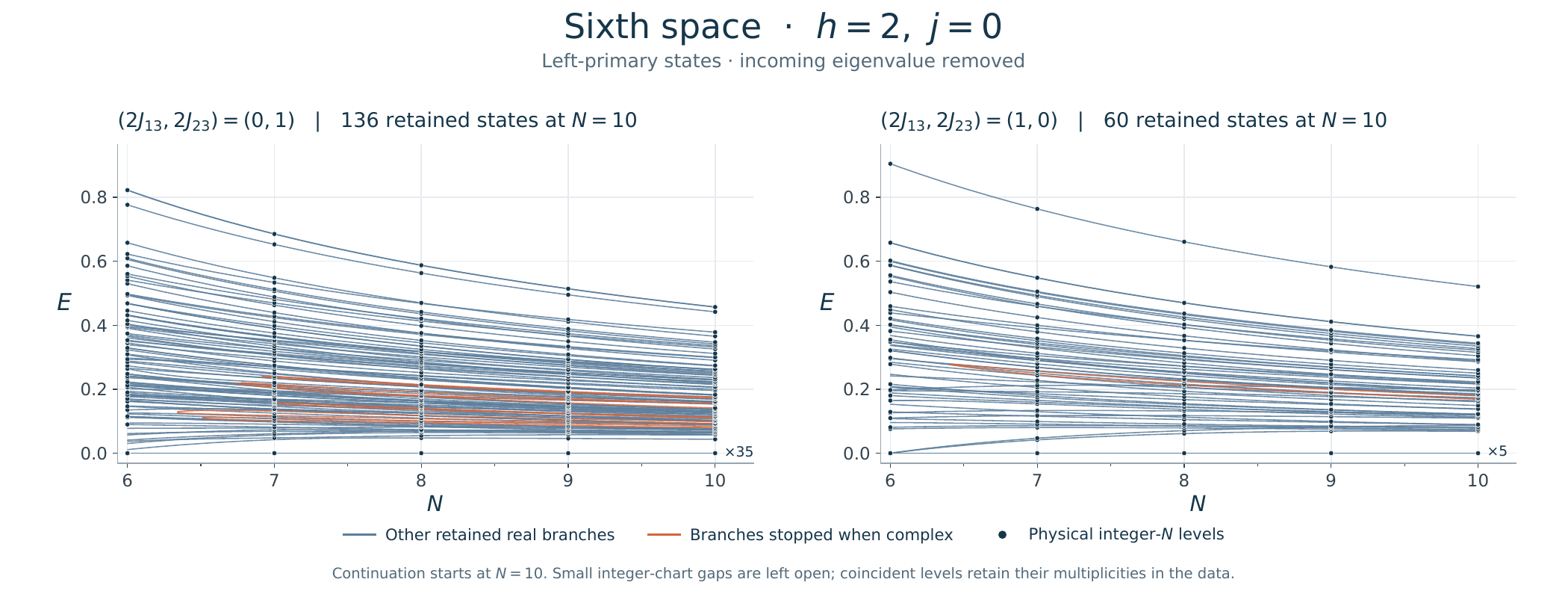}
  \caption{Following $N$ for left-primary states in the sixth cochain space at $h=2,j=0$ in the Cartan-weight sectors $(2J_{13},2J_{23})=(0,1)$ and $(1,0)$. }
  \label{fig:followN-h2-sixth-primary}
\end{figure}

\begin{figure}[H]
  \centering
  \includegraphics[width=\linewidth]{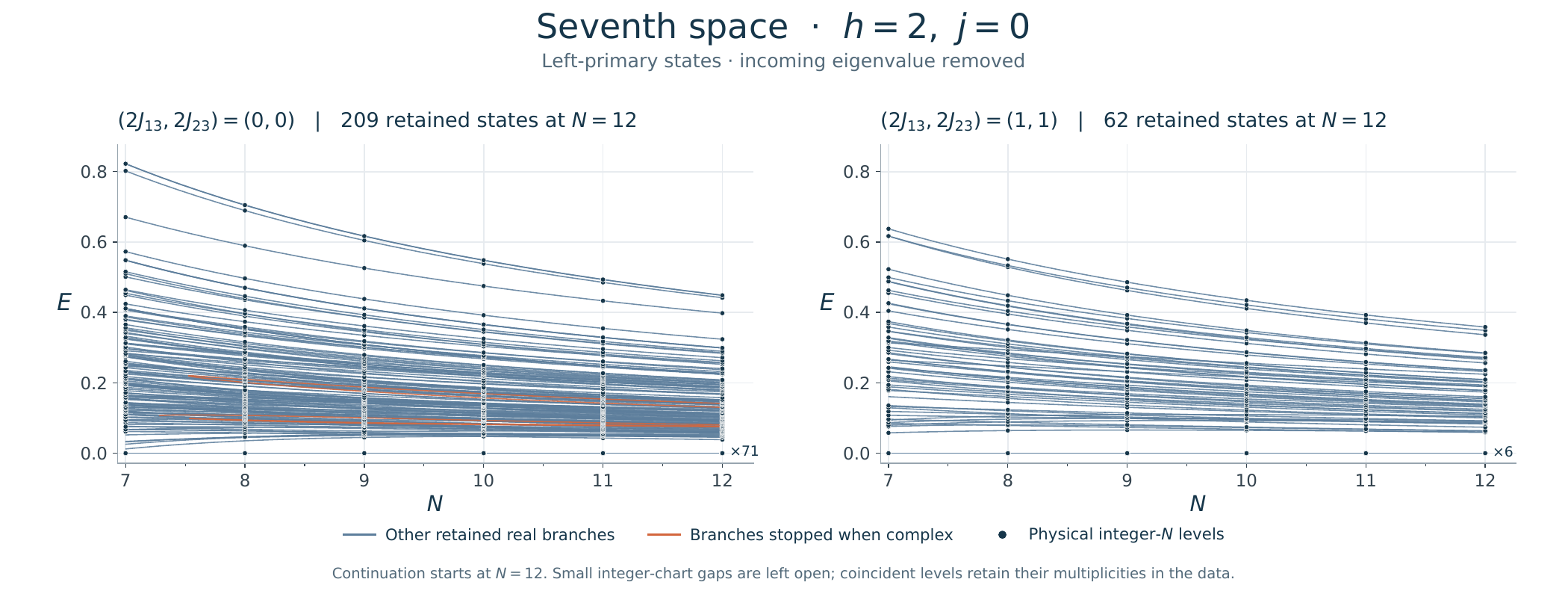}
  \caption{Following $N$ for left-primary states in the seventh cochain space at $h=2,j=0$ in the Cartan-weight sectors $(2J_{13},2J_{23})=(0,0)$ and $(1,1)$.}
  \label{fig:followN-h2-seventh-primary}
\end{figure}

\begin{figure}[H]
  \centering
  \includegraphics[width=\linewidth]{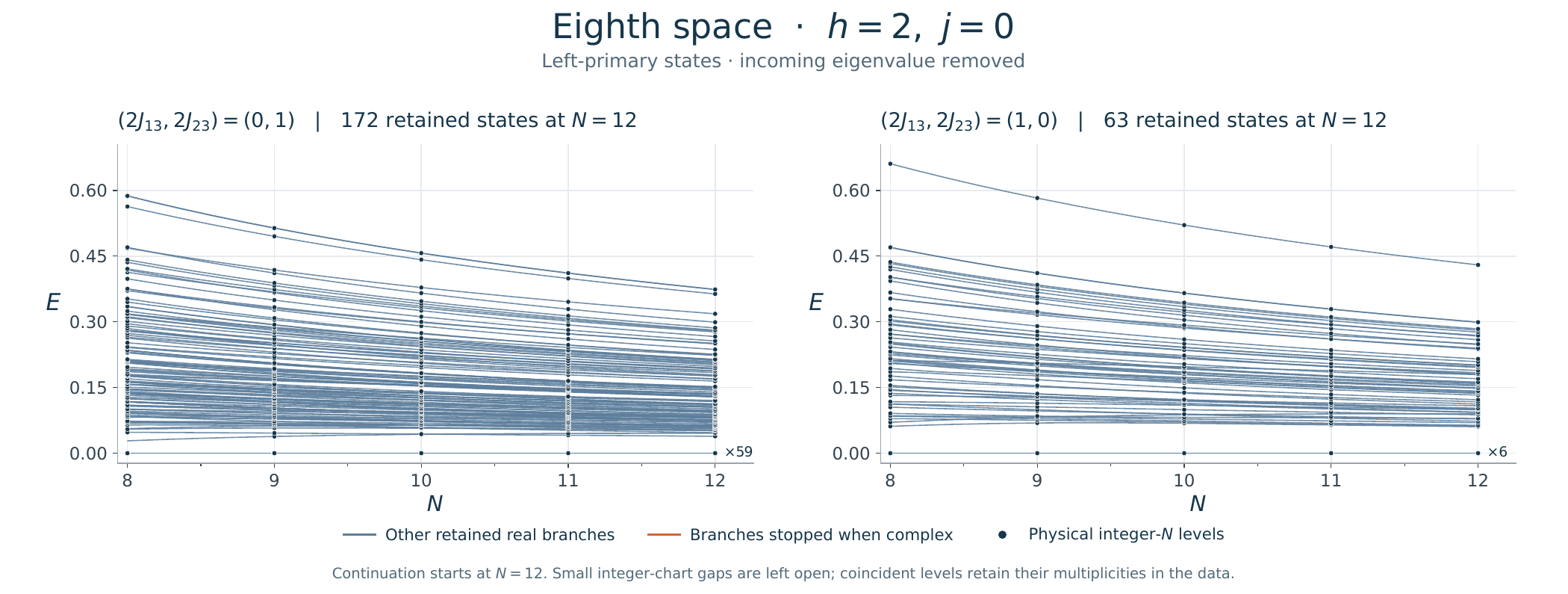}
  \caption{Following $N$ for left-primary states in the eighth cochain space at $h=2,j=0$ in the Cartan-weight sectors $(2J_{13},2J_{23})=(0,1)$ and $(1,0)$.}
  \label{fig:followN-h2-eighth-primary}
\end{figure}
\section{Degeneracy stabilization}\label{appendix:multigrav_mon}
\subsection{Multi-graviton stabilization}\label{appendix:multigrav_stab}
In this subsection, we demonstrate the stabilization of multi-graviton degeneracies as the allowed total cycle length, which we denote as $t$, increases at large $N$. The naive application of the stringy exclusion principle annihilates multi-gravitons with $t>N$.

For $(h,j)=(1,0)$, we find
\begin{equation}
\begin{aligned}
\tilde j=0&:\quad \underset{t=1}{5}\to \underset{t\ge 2}{\boxed{9}} \\[4pt]
\tilde j=\frac12&:\quad \underset{t=1}{10}\to \underset{t=2}{40}\to \underset{t\ge 3}{\boxed{52}} \\[4pt]
\tilde j=1&:\quad \underset{t=1}{5}\to \underset{t=2}{62}\to \underset{t=3}{128}\to \underset{t\ge 4}{\boxed{141}} \\[4pt]
\tilde j=\frac32&:\quad \underset{t=1}{0}\to \underset{t=2}{40}\to \underset{t=3}{170}\to \underset{t=4}{240}\to \underset{t\ge 5}{\boxed{246}} \\[4pt]
\tilde j=2&:\quad \underset{t=1}{0}\to \underset{t=2}{9}\to \underset{t=3}{128}\to \underset{t=4}{284}\to \underset{t=5}{322}\to \underset{t\ge 6}{\boxed{323}} \\[4pt]
\tilde j=\frac52&:\quad \underset{t=1}{0}\to \underset{t=2}{0}\to \underset{t=3}{52}\to \underset{t=4}{240}\to \underset{t=5}{348}\to \underset{t\ge 6}{\boxed{358}} \\[4pt]
\tilde j=3&:\quad \underset{t=1}{0}\to \underset{t=2}{0}\to \underset{t=3}{9}\to \underset{t=4}{141}\to \underset{t=5}{322}\to \underset{t=6}{366}\to \underset{t\ge 7}{\boxed{367}}
\end{aligned}
\end{equation}

For $(h,j)=(2,0)$, we find
\begin{equation}
\begin{aligned}
\tilde j=0&:\quad \underset{t=1}{6}\to \underset{t=2}{38}\to \underset{t=3}{60}\to \underset{t\ge 4}{\boxed{61}} \\[4pt]
\tilde j=\frac12&:\quad \underset{t=1}{12}\to \underset{t=2}{150}\to \underset{t=3}{410}\to \underset{t=4}{514}\to \underset{t\ge 5}{\boxed{520}} \\[4pt]
\tilde j=1&:\quad \underset{t=1}{6}\to \underset{t=2}{224}\to \underset{t=3}{1107}\to \underset{t=4}{1970}\to \underset{t=5}{2198}\to \underset{t\ge 6}{\boxed{2213}} \\[4pt]
\tilde j=\frac32&:\quad \underset{t=1}{0}\to \underset{t=2}{150}\to \underset{t=3}{1514}\to \underset{t=4}{4242}\to \underset{t=5}{5830}\to \underset{t=6}{6134}\to \underset{t\ge 7}{\boxed{6154}} \\[4pt]
\tilde j=2&:\quad \underset{t=1}{0}\to \underset{t=2}{38}\to \underset{t=3}{1107}\to \underset{t=4}{5450} \\[4pt]
&\phantom{:}\quad\to \underset{t=5}{10334}\to \underset{t=6}{12155}\to \underset{t=7}{12418}\to \underset{t\ge 8}{\boxed{12433}} \\[4pt]
\tilde j=\frac52&:\quad \underset{t=1}{0}\to \underset{t=2}{0}\to \underset{t=3}{410}\to \underset{t=4}{4242}\to \underset{t=5}{12486} \\[4pt]
&\phantom{:}\quad\to \underset{t=6}{18016}\to \underset{t=7}{19388}\to \underset{t=8}{19534}\to \underset{t\ge 9}{\boxed{19540}} \\[4pt]
\tilde j=3&:\quad \underset{t=1}{0}\to \underset{t=2}{0}\to \underset{t=3}{60}\to \underset{t=4}{1970}\to \underset{t=5}{10334}\to \underset{t=6}{20482} \\[4pt]
&\phantom{:}\quad\to \underset{t=7}{24660}\to \underset{t=8}{25355}\to \underset{t=9}{25405}\to \underset{t\ge 10}{\boxed{25406}}
\end{aligned}
\end{equation}

For $(h,j)=(3,0)$, we find
\begin{equation}
\begin{aligned}
\tilde j=0&:\quad \underset{t=1}{6}\to \underset{t=2}{70}\to \underset{t=3}{232}\to \underset{t=4}{322}\to \underset{t\ge 5}{\boxed{327}} \\[4pt]
\tilde j=\frac12&:\quad \underset{t=1}{12}\to \underset{t=2}{288}\to \underset{t=3}{1496}\to \underset{t=4}{3048}\to \underset{t=5}{3606}\to \underset{t\ge 6}{\boxed{3644}} \\[4pt]
\tilde j=1&:\quad \underset{t=1}{6}\to \underset{t=2}{436}\to \underset{t=3}{3919}\to \underset{t=4}{12083} \\[4pt]
&\phantom{:}\quad\to \underset{t=5}{18550}\to \underset{t=6}{20249}\to \underset{t=7}{20383}\to \underset{t\ge 8}{\boxed{20384}} \\[4pt]
\tilde j=\frac32&:\quad \underset{t=1}{0}\to \underset{t=2}{288}\to \underset{t=3}{5310}\to \underset{t=4}{26060}\to \underset{t=5}{55778} \\[4pt]
&\phantom{:}\quad\to \underset{t=6}{71776}\to \underset{t=7}{75138}\to \underset{t=8}{75428}\to \underset{t\ge 9}{\boxed{75434}} \\[4pt]
\tilde j=2&:\quad \underset{t=1}{0}\to \underset{t=2}{70}\to \underset{t=3}{3919}\to \underset{t=4}{33406}\to \underset{t=5}{105690}\to \underset{t=6}{173821} \\[4pt]
&\phantom{:}\quad\to \underset{t=7}{200431}\to \underset{t=8}{205180}\to \underset{t=9}{205605}\to \underset{t\ge 10}{\boxed{205620}} \\[4pt]
\tilde j=\frac52&:\quad \underset{t=1}{0}\to \underset{t=2}{0}\to \underset{t=3}{1496}\to \underset{t=4}{26060}\to \underset{t=5}{130366}\to \underset{t=6}{293972} \\[4pt]
&\phantom{:}\quad\to \underset{t=7}{400424}\to \underset{t=8}{432076}\to \underset{t=9}{437016}\to \underset{t=10}{437452}\to \underset{t\ge 11}{\boxed{437472}} \\[4pt]
\tilde j=3&:\quad \underset{t=1}{0}\to \underset{t=2}{0}\to \underset{t=3}{232}\to \underset{t=4}{12083}\to \underset{t=5}{105690}\to \underset{t=6}{349990}\to \underset{t=7}{605612} \\[4pt]
&\phantom{:}\quad\to \underset{t=8}{724344}\to \underset{t=9}{752145}\to \underset{t=10}{755939}\to \underset{t=11}{756252}\to \underset{t\ge 12}{\boxed{756267}}
\end{aligned}
\end{equation}
\subsection{Multi-graviton stabilization in the longest cochain complex}
\newcommand{\gravAtT}[2]{\underset{t=#1}{#2}}
\newcommand{\gravStable}[2]{\underset{t\geq #1}{\boxed{#2}}}

For $(h,j)=(1,0)$, we find
\begin{equation}
\label{eq:graviton-outer-singlet-h1}
\begin{aligned}
\tilde j=0 &: \gravAtT{1}{5} \to \gravStable{2}{9} \\
\tilde j=\tfrac12 &: \gravAtT{1}{0} \to \gravAtT{2}{4} \to \gravStable{3}{8} \\
\tilde j=1 &: \gravAtT{1}{0} \to \gravAtT{2}{9} \to \gravAtT{3}{23} \to \gravStable{4}{28} \\
\tilde j=\tfrac32 &: \gravAtT{1}{0} \to \gravAtT{2}{0} \to \gravAtT{3}{8} \to \gravAtT{4}{20} \to \gravStable{5}{24} \\
\tilde j=2 &: \gravAtT{1}{0} \to \gravAtT{2}{0} \to \gravAtT{3}{9} \to \gravAtT{4}{28} \to \gravAtT{5}{35} \to \gravStable{6}{36} \\
\tilde j=\tfrac52 &: \gravAtT{1}{0} \to \gravAtT{2}{0} \to \gravAtT{3}{0} \to \gravAtT{4}{8} \to \gravAtT{5}{24} \to \gravStable{6}{28} \\
\tilde j=3 &: \gravAtT{1}{0} \to \gravAtT{2}{0} \to \gravAtT{3}{0} \to \gravAtT{4}{9} \to \gravAtT{5}{28} \to \gravAtT{6}{36} \to \gravStable{7}{37}
\end{aligned}
\end{equation}

For $(h,j)=(2,0)$, we find
\begin{equation}
\label{eq:graviton-outer-singlet-h2}
\begin{aligned}
\tilde j=0 &: \gravAtT{1}{6} \to \gravAtT{2}{38} \to \gravAtT{3}{60} \to \gravStable{4}{61} \\
\tilde j=\tfrac12 &: \gravAtT{1}{0} \to \gravAtT{2}{8} \to \gravAtT{3}{64} \to \gravAtT{4}{108} \to \gravStable{5}{112} \\
\tilde j=1 &: \gravAtT{1}{0} \to \gravAtT{2}{38} \to \gravAtT{3}{180} \to \gravAtT{4}{345} \to \gravAtT{5}{412} \to \gravStable{6}{419} \\
\tilde j=\tfrac32 &: \gravAtT{1}{0} \to \gravAtT{2}{0} \to \gravAtT{3}{64} \to \gravAtT{4}{328} \to \gravAtT{5}{584} \to \gravAtT{6}{668} \to \gravStable{7}{676} \\
\tilde j=2 &: \gravAtT{1}{0} \to \gravAtT{2}{0} \to \gravAtT{3}{60} \to \gravAtT{4}{345} \to \gravAtT{5}{782} \\
  &\qquad \to \gravAtT{6}{1028} \to \gravAtT{7}{1095} \to \gravStable{8}{1102} \\
\tilde j=\tfrac52 &: \gravAtT{1}{0} \to \gravAtT{2}{0} \to \gravAtT{3}{0} \to \gravAtT{4}{108} \to \gravAtT{5}{584} \\
  &\qquad \to \gravAtT{6}{1112} \to \gravAtT{7}{1300} \to \gravAtT{8}{1332} \to \gravStable{9}{1336} \\
\tilde j=3 &: \gravAtT{1}{0} \to \gravAtT{2}{0} \to \gravAtT{3}{0} \to \gravAtT{4}{61} \to \gravAtT{5}{412} \\
  &\qquad \to \gravAtT{6}{1028} \to \gravAtT{7}{1446} \to \gravAtT{8}{1560} \to \gravAtT{9}{1571} \to \gravStable{10}{1572}
\end{aligned}
\end{equation}

For $(h,j)=(3,0)$, we find
\begin{equation}
\label{eq:graviton-outer-singlet-h3}
\begin{aligned}
\tilde j=0 &: \gravAtT{1}{6} \to \gravAtT{2}{70} \to \gravAtT{3}{232} \to \gravAtT{4}{322} \to \gravStable{5}{327} \\
\tilde j=\tfrac12 &: \gravAtT{1}{0} \to \gravAtT{2}{8} \to \gravAtT{3}{168} \to \gravAtT{4}{612} \to \gravAtT{5}{884} \to \gravStable{6}{912} \\
\tilde j=1 &: \gravAtT{1}{0} \to \gravAtT{2}{70} \to \gravAtT{3}{672} \to \gravAtT{4}{2018} \to \gravAtT{5}{3324} \\
  &\qquad \to \gravAtT{6}{3855} \to \gravAtT{7}{3925} \to \gravStable{8}{3926}
\end{aligned}
\end{equation}

\subsection{Monotone stabilization in the longest cochain complex}
The rescaled $h(N)$ is well-defined at $N=1,0$, despite that $\widetilde{\bf H}(N)$ is singular because of the universal factor $\frac{1}{N(N-1)}$. Hence, from the perspective of $h(N)$, the monotone space can be defined at $N=1$ as well. In this section, we present the
monotone subspace even at $N=1$ following this definition.

\newcommand{\monAtN}[2]{\underset{N=#1}{#2}}
\newcommand{\monPlateau}[3]{\underset{N\geq #1}{\boxed{#3}}}

For $(h,j)=(1,0)$, we find
\begin{equation}
\label{eq:monotone-stabilization-h1}
\begin{aligned}
\tilde j=0         &: \monAtN{1}{8} \to \monPlateau{2}{11}{9} \\
\tilde j=\tfrac12 &: \monAtN{1}{0} \to \monAtN{2}{6} \to \monPlateau{3}{11}{8} \\
\tilde j=1         &: \monAtN{1}{0} \to \monAtN{2}{9} \to \monAtN{3}{26}
                       \to \monPlateau{4}{11}{28} \\
\tilde j=\tfrac32 &: \monAtN{1}{0} \to \monAtN{2}{0} \to \monAtN{3}{8}
                       \to \monAtN{4}{22} \to \monPlateau{5}{11}{24} \\
\tilde j=2         &: \monAtN{1}{0} \to \monAtN{2}{0} \to \monAtN{3}{9}
                       \to \monAtN{4}{28} \to \monAtN{5}{35} \to \monPlateau{6}{11}{36} \\
\tilde j=\tfrac52 &: \monAtN{1}{0} \to \monAtN{2}{0} \to \monAtN{3}{0}
                       \to \monAtN{4}{8} \to \monAtN{5}{24} \to \monPlateau{6}{11}{28} \\
\tilde j=3         &: \monAtN{1}{0} \to \monAtN{2}{0} \to \monAtN{3}{0}
                       \to \monAtN{4}{9} \to \monAtN{5}{28} \to \monAtN{6}{36}
                       \to \monPlateau{7}{11}{37}
\end{aligned}
\end{equation}

For $(h,j)=(2,0)$, we find
\begin{equation}
\label{eq:monotone-stabilization-h2}
\begin{aligned}
\tilde j=0         &: \monAtN{1}{39} \to \monAtN{2}{60} \to \monPlateau{3}{13}{61} \\
\tilde j=\tfrac12 &: \monAtN{1}{0} \to \monAtN{2}{54} \to \monAtN{3}{104}
                       \to \monPlateau{4}{13}{112} \\
\tilde j=1         &: \monAtN{1}{0} \to \monAtN{2}{60} \to \monAtN{3}{310}
                       \to \monAtN{4}{403} \to \monAtN{5}{418} \to \monPlateau{6}{13}{419} \\
\tilde j=\tfrac32 &: \monAtN{1}{0} \to \monAtN{2}{0} \to \monAtN{3}{104}
                       \to \monAtN{4}{500} \to \monAtN{5}{654} \to \monAtN{6}{674}
                       \to \monPlateau{7}{13}{676} \\
\tilde j=2         &: \monAtN{1}{0} \to \monAtN{2}{0} \to \monAtN{3}{61}
                       \to \monAtN{4}{403} \to \monAtN{5}{916} \\
                   &\qquad \to \monAtN{6}{1075} \to \monAtN{7}{1100}
                       \to \monPlateau{8}{13}{1102} \\
\tilde j=\tfrac52 &: \monAtN{1}{0} \to \monAtN{2}{0} \to \monAtN{3}{0}
                       \to \monAtN{4}{112} \to \monAtN{5}{654} \\
                   &\qquad \to \monAtN{6}{1192} \to \monAtN{7}{1316}
                       \to \monAtN{8}{1334} \to \monPlateau{9}{13}{1336} \\
\tilde j=3         &: \monAtN{1}{0} \to \monAtN{2}{0} \to \monAtN{3}{0}
                       \to \monAtN{4}{61} \to \monAtN{5}{418} \\
                   &\qquad \to \monAtN{6}{1075} \to \monAtN{7}{1479}
                       \to \monAtN{8}{1563} \to \monAtN{9}{1571} \to \monPlateau{10}{13}{1572}
\end{aligned}
\end{equation}

For $(h,j)=(3,0)$, the first three cochain spaces give
\begin{equation}
\label{eq:monotone-stabilization-h3}
\begin{aligned}
\tilde j=0         &: \monAtN{1}{152} \to \monAtN{2}{305} \to \monAtN{3}{326}
                       \to \monPlateau{4}{11}{327} \\
\tilde j=\tfrac12 &: \monAtN{1}{0} \to \monAtN{2}{338} \to \monAtN{3}{784}
                       \to \monAtN{4}{904} \to \monPlateau{5}{11}{912} \\
\tilde j=1         &: \monAtN{1}{0} \to \monAtN{2}{305} \to \monAtN{3}{2439}
                       \to \monAtN{4}{3620} \to \monAtN{5}{3887} \to \monAtN{6}{3925}
                       \to \monPlateau{7}{11}{3926}
\end{aligned}
\end{equation}

\section{Monotone and fortuitous wavefunctions at $N=3$}\label{appen:extra_mo_for_N3}
The presentation of the eigenstates uses the following conventions:
\bea
&&\Pi_3= \frac1{6}\sum_{\sigma \in S_3 } U_L(\sigma) U_R(\sigma),\quad \ket{R_{ab}}_R=\frac{1}{2}(\psi^{+,(a)}-\psi^{+,(b)})(\bar\psi^{+,(a)}-\bar\psi^{+,(b)})\ket{0}
\eea
and the wavefunction of the length $3$ twisted sector is defined by summing over the elements within the conjugacy class.
\subsubsection*{$h=1,j=0$}
\begin{samepage}
Three monotone primaries at $h=1,j=0$ transform under $(C_1,C_2)=(0,2)$, the explicit wavefunction of the bottom component takes the form 
\begin{align}
 \ket{\Psi^{(0,1)}_{0,-1}}={}&\frac1{\sqrt2}\Pi_3\Biggl[\frac{2\sqrt2}{3}\Bigl( -\psi^{-,(a)}_{-1/2}\psi^{+,(a)}_{-1/2}\; +2\psi^{-,(a)}_{-1/2}\psi^{+,(b)}_{-1/2}\; -\psi^{-,(c)}_{-1/2}\,\psi^{+,(a)}_{-1/2}\notag\\
 &\quad +\psi^{+,(c)}_{-1/2}\,\psi^{-,(a)}_{-1/2}\; +\psi^{-,(c)}_{-1/2}\psi^{+,(c)}_{-1/2}\Bigr)\ket{0_a0_b0_c}_L\otimes\ket{R_{ab}}_R\Biggr]\notag\\
 &+\frac1{\sqrt2}\,
   \psi^-_{-1/6}\psi^-_{+1/6}\ket{\Omega}_{(3)}.
 \label{eq:low-h1-state}
\end{align}
\end{samepage}
\subsubsection*{$h=\frac{3}{2},j=\frac{1}{2}$}
Two monotone primaries  $h=\frac{3}{2}, j=\frac{1}{2}$ transform under $(C_1,C_2)=\left(0,\frac34\right)$, the bottom takes the form
\begin{align}
 \ket{\Phi^{(0,1/2)}_{0,-1/2}}={}&\frac1{\sqrt6}\Pi_3\Biggl[\frac{2\sqrt{10}}{15}\Bigl(-\psi^{-,(c)}_{-1/2}\psi^{+,(c)}_{-1/2}\,\bar\psi^{+,(a)}_{-1/2}\; +\psi^{-,(c)}_{-1/2}\,(\bar\psi^{+,(a)}_{-1/2}-2\bar\psi^{+,(b)}_{-1/2}) \psi^{+,(a)}_{-1/2}\notag\\
 &\quad +\bar\psi^{+,(c)}_{-1/2}\psi^{-,(c)}_{-1/2} \psi^{+,(c)}_{-1/2}\; -\bar\psi^{+,(c)}_{-1/2}\psi^{-,(c)}_{-1/2}\,\psi^{+,(a)}_{-1/2}\; +\bar\psi^{+,(c)}_{-1/2}\psi^{+,(c)}_{-1/2}\,\psi^{-,(a)}_{-1/2}\notag\\
 &\quad +\bar\psi^{+,(c)}_{-1/2}\,(3\psi^{-,(a)}_{-1/2}-2\psi^{-,(b)}_{-1/2}) \psi^{+,(a)}_{-1/2}\notag\\
 &\quad +\psi^{+,(c)}_{-1/2}\,\bigl(\bar\psi^{+,(a)}_{-1/2}\psi^{-,(a)}_{-1/2} +2\psi^{+,(a)}_{-1/2}\bar\psi^{-,(a)}_{-1/2} +2\bar\psi^{-,(b)}_{-1/2}\psi^{+,(a)}_{-1/2}\bigr)\notag\\
 &\quad -\bar\psi^{+,(a)}_{-1/2}\psi^{-,(a)}_{-1/2} \psi^{+,(a)}_{-1/2}\; -2\psi^{-,(b)}_{-1/2}\bar\psi^{+,(a)}_{-1/2} (\psi^{+,(a)}_{-1/2}-\psi^{+,(b)}_{-1/2})\notag\\
 &\quad -2\psi^{+,(b)}_{-1/2}\psi^{+,(a)}_{-1/2} \bar\psi^{-,(a)}_{-1/2}\Bigr)\ket{0_a0_b0_c}_L\otimes\ket{R_{ab}}_R\Biggr]
 \notag\\
 &+\sqrt{\frac56}\Biggl[\frac1{\sqrt3}\,\psi^-_{+1/6}\Bigl(
   \bar\alpha^2_{-1/3}\alpha^1_{-1/3}
  -\alpha^2_{-1/3}\bar\alpha^1_{-1/3}
  -\psi^+_{-5/6}\bar\psi^-_{+1/6}\Bigr)\Biggr]\ket{\Omega}_{(3)}.
 \label{eq:low-h32-state}
\end{align}

\subsubsection*{$h=2,j=0$}
We have the following BPS states decomposition: 
\be
\mathcal P_{63}
=
\underset{\text{monotone}}{\underline{3(0,0)}} 
\oplus\left(\tfrac12,\tfrac12\right)
\oplus2\left(\tfrac12,\tfrac32\right)
\oplus\left(\tfrac32,\tfrac32\right)
\oplus\left(\tfrac32,\tfrac52\right)
\ee
\paragraph{The
\(\left(\frac12,\frac12\right)\) representation.}

The normalized lowest-weight representative is
\begin{align}
{}& \sqrt{\frac{1}{30}}\Pi_3\Bigl[\frac{2}{3\sqrt3}\Bigl(\notag\\*
 &\quad \psi^{-,(b)}_{-\frac12}\,\bar\psi^{+,(a)}_{-\frac12}\,\alpha^{1,(a)}_{-1}\; -\psi^{-,(b)}_{-\frac12}\,\psi^{+,(a)}_{-\frac12}\,\bar\alpha^{1,(a)}_{-1}\; +2\psi^{-,(b)}_{-\frac12}\,\psi^{+,(b)}_{-\frac12}\,\bar\alpha^{1,(a)}_{-1}\notag\\
 &\quad -2\bar\psi^{-,(b)}_{-\frac12}\,\psi^{+,(a)}_{-\frac12}\,\alpha^{1,(a)}_{-1}\; +2\bar\psi^{+,(b)}_{-\frac12}\,\psi^{-,(a)}_{-\frac12}\,\alpha^{1,(a)}_{-1}\; -\bar\psi^{+,(b)}_{-\frac12}\,\psi^{-,(b)}_{-\frac12}\,\alpha^{1,(a)}_{-1}\notag\\
 &\quad +\psi^{+,(b)}_{-\frac12}\,\psi^{-,(a)}_{-\frac12}\,\bar\alpha^{1,(a)}_{-1}\; -\psi^{+,(b)}_{-\frac12}\,\bar\psi^{-,(a)}_{-\frac12}\,\alpha^{1,(a)}_{-1}\; -\psi^{+,(b)}_{-\frac12}\,\bar\psi^{-,(b)}_{-\frac12}\,\alpha^{1,(a)}_{-1}\notag\\
 &\quad -\psi^{-,(c)}_{-\frac12}\,\bar\psi^{+,(a)}_{-\frac12}\,\alpha^{1,(a)}_{-1}\; +\psi^{-,(c)}_{-\frac12}\,\psi^{+,(a)}_{-\frac12}\,\bar\alpha^{1,(a)}_{-1}\; +\psi^{-,(c)}_{-\frac12}\,\alpha^{1,(b)}_{-1}\,\bar\psi^{+,(a)}_{-\frac12}\notag\\
 &\quad -\psi^{-,(c)}_{-\frac12}\,\bar\alpha^{1,(b)}_{-1}\,\psi^{+,(a)}_{-\frac12}\; +2\bar\psi^{-,(c)}_{-\frac12}\,\psi^{+,(a)}_{-\frac12}\,\alpha^{1,(a)}_{-1}\; -2\bar\psi^{-,(c)}_{-\frac12}\,\alpha^{1,(b)}_{-1}\,\psi^{+,(a)}_{-\frac12}\notag\\
 &\quad -2\bar\psi^{+,(c)}_{-\frac12}\,\psi^{-,(a)}_{-\frac12}\,\alpha^{1,(a)}_{-1}\; +2\bar\psi^{+,(c)}_{-\frac12}\,\alpha^{1,(b)}_{-1}\,\psi^{-,(a)}_{-\frac12}\; +\psi^{+,(c)}_{-\frac12}\,\bar\psi^{-,(a)}_{-\frac12}\,\alpha^{1,(a)}_{-1}\notag\\
 &\quad -\psi^{+,(c)}_{-\frac12}\,\psi^{-,(a)}_{-\frac12}\,\bar\alpha^{1,(a)}_{-1}\; +\psi^{+,(c)}_{-\frac12}\,\bar\alpha^{1,(b)}_{-1}\,\psi^{-,(a)}_{-\frac12}\; -\psi^{+,(c)}_{-\frac12}\,\alpha^{1,(b)}_{-1}\,\bar\psi^{-,(a)}_{-\frac12}\notag\\
 &\quad +\alpha^{1,(c)}_{-1}\,\bar\psi^{+,(a)}_{-\frac12}\,\psi^{-,(a)}_{-\frac12}\; +\alpha^{1,(c)}_{-1}\,\psi^{+,(a)}_{-\frac12}\,\bar\psi^{-,(a)}_{-\frac12}\; -\alpha^{1,(c)}_{-1}\,\bar\psi^{+,(b)}_{-\frac12}\,\psi^{-,(a)}_{-\frac12}\notag\\
 &\quad -\alpha^{1,(c)}_{-1}\,\psi^{+,(b)}_{-\frac12}\,\bar\psi^{-,(a)}_{-\frac12}\; -2\bar\alpha^{1,(c)}_{-1}\,\psi^{-,(a)}_{-\frac12}\,\psi^{+,(a)}_{-\frac12}\notag\\
 &\quad -2\bar\alpha^{1,(c)}_{-1}\,\psi^{+,(b)}_{-\frac12}\,\psi^{-,(a)}_{-\frac12}\Bigr)\ket{0_a0_b0_c}_L\otimes\ket{R_{ab}}_R\Bigr]\notag\\
&+\sqrt{\frac{29}{30}}\Bigl[\frac{1}{3\sqrt{174}}\Bigl(\notag\\*
 &\quad -9\psi^-_{-\frac16}\bar\psi^-_{-\frac16}\alpha^1_{-\frac23}\; +5\psi^-_{+\frac16}\bar\psi^-_{-\frac16}\bar\alpha^2_{-\frac13}\alpha^1_{-\frac13}\alpha^1_{-\frac13}\notag\\
 &\quad -10\psi^-_{-\frac16}\psi^-_{+\frac16}\bar\alpha^2_{-\frac13}\alpha^1_{-\frac13}\bar\alpha^1_{-\frac13}\; -5\psi^-_{+\frac16}\bar\psi^-_{-\frac16}\alpha^1_{-\frac13}\alpha^2_{-\frac13}\bar\alpha^1_{-\frac13}\notag\\
 &\quad +10\psi^-_{-\frac16}\psi^-_{+\frac16}\alpha^2_{-\frac13}\bar\alpha^1_{-\frac13}\bar\alpha^1_{-\frac13}\; -2\psi^-_{+\frac16}\bar\psi^-_{-\frac56}\alpha^1_{-\frac13}\; -9\psi^-_{-\frac56}\psi^-_{+\frac16}\bar\alpha^1_{-\frac13}\notag\\
 &\quad -5\psi^-_{-\frac16}\bar\psi^-_{+\frac16}\bar\alpha^2_{-\frac13}\alpha^1_{-\frac13}\alpha^1_{-\frac13}\; +5\psi^-_{-\frac16}\bar\psi^-_{+\frac16}\alpha^1_{-\frac13}\alpha^2_{-\frac13}\bar\alpha^1_{-\frac13}\; -11\psi^-_{-\frac56}\bar\psi^-_{+\frac16}\alpha^1_{-\frac13}\notag\\
 &\quad -5\psi^-_{+\frac16}\bar\psi^-_{+\frac16}\alpha^1_{-\frac43}\; -11\psi^-_{+\frac16}\bar\psi^-_{+\frac16}\bar\alpha^2_{-\frac13}\alpha^1_{-\frac23}\alpha^1_{-\frac13}\; +8\psi^-_{+\frac16}\bar\psi^-_{+\frac16}\alpha^1_{-\frac23}\alpha^2_{-\frac13}\bar\alpha^1_{-\frac13}\notag\\
 &\quad +3\psi^-_{+\frac16}\bar\psi^-_{+\frac16}\alpha^1_{-\frac13}\alpha^2_{-\frac13}\bar\alpha^1_{-\frac23}\; -3\psi^-_{+\frac16}\bar\psi^-_{+\frac16}\bar\alpha^2_{-\frac23}\alpha^1_{-\frac13}\alpha^1_{-\frac13}\notag\\
 &\quad +3\psi^-_{+\frac16}\bar\psi^-_{+\frac16}\alpha^1_{-\frac13}\alpha^2_{-\frac23}\bar\alpha^1_{-\frac13}\; -2\bar\psi^+_{-\frac56}\psi^-_{-\frac16}\psi^-_{+\frac16}\bar\psi^-_{+\frac16}\alpha^1_{-\frac13}\notag\\
 &\quad +11\psi^-_{+\frac16}\psi^+_{-\frac56}\bar\psi^-_{-\frac16}\bar\psi^-_{+\frac16}\alpha^1_{-\frac13}\; +9\psi^-_{-\frac16}\psi^-_{+\frac16}\psi^+_{-\frac56}\bar\psi^-_{+\frac16}\bar\alpha^1_{-\frac13}\Bigr)\Bigr]\ket{\Omega}_{(3)}.
\label{eq:n3-D}
\end{align}

\paragraph{The
\(\left(\frac32,\frac32\right)\) representation.}

A normalized representative entirely in the three-cycle sector is
\begin{align}
& \Bigl[\frac{1}{6\sqrt5}\Bigl( -2\psi^-_{+\frac16}\bar\psi^-_{-\frac16}\alpha^1_{-\frac13}\alpha^1_{-\frac13}\alpha^1_{-\frac13}\; +4\psi^-_{-\frac16}\psi^-_{+\frac16}\alpha^1_{-\frac13}\alpha^1_{-\frac13}\bar\alpha^1_{-\frac13}\notag\\
 &\quad +2\psi^-_{-\frac16}\bar\psi^-_{+\frac16}\alpha^1_{-\frac13}\alpha^1_{-\frac13}\alpha^1_{-\frac13}\; +5\psi^-_{+\frac16}\bar\psi^-_{+\frac16}\alpha^1_{-\frac23}\alpha^1_{-\frac13}\alpha^1_{-\frac13}\Bigr)\Bigr]\ket{\Omega}_{(3)}.
\label{eq:n3-H}
\end{align}

\paragraph{The
\(\left(\frac32,\frac52\right)\) representation.}

The unique normalized representative is
\begin{align}
\frac{1}{\sqrt6}\psi^-_{-\frac16}\psi^-_{+\frac16}\alpha^1_{-\frac13}\alpha^1_{-\frac13}\alpha^1_{-\frac13}\ket{\Omega}_{(3)}.
\label{eq:n3-I}
\end{align}
The wavefunction of this state is simple because of the large representation argument made in \cite{Chang:2025wgo}

\paragraph{The
\(\left(0,0\right)\) representation.}

All three primaries in this sector are monotones.
\begin{align}
 &\Biggl[\frac{1}{54\sqrt{110}}\Bigl(\notag\\*
 &\quad 32\psi^{-}_{-\frac{1}{6}}\,\bar\psi^{-}_{-\frac{1}{6}}\,\bar\alpha^{2}_{-\frac{1}{3}}\,\alpha^{1}_{-\frac{1}{3}}\; -32\psi^{-}_{-\frac{1}{6}}\,\bar\psi^{-}_{-\frac{1}{6}}\,\alpha^{2}_{-\frac{1}{3}}\,\bar\alpha^{1}_{-\frac{1}{3}}\; -52\psi^{-}_{-\frac{5}{6}}\,\bar\psi^{-}_{-\frac{1}{6}}\notag\\
 &\quad -52\psi^{-}_{-\frac{1}{6}}\,\bar\psi^{-}_{-\frac{5}{6}}\; +14\psi^{-}_{+\frac{1}{6}}\,\bar\psi^{-}_{-\frac{1}{6}}\,\bar\alpha^{2}_{-\frac{1}{3}}\,\alpha^{1}_{-\frac{2}{3}}\; -28\psi^{-}_{-\frac{1}{6}}\,\psi^{-}_{+\frac{1}{6}}\,\bar\alpha^{2}_{-\frac{1}{3}}\,\bar\alpha^{1}_{-\frac{2}{3}}\notag\\
 &\quad +14\psi^{-}_{+\frac{1}{6}}\,\bar\psi^{-}_{-\frac{1}{6}}\,\alpha^{2}_{-\frac{1}{3}}\,\bar\alpha^{1}_{-\frac{2}{3}}\; -14\psi^{-}_{+\frac{1}{6}}\,\bar\psi^{-}_{-\frac{1}{6}}\,\bar\alpha^{2}_{-\frac{2}{3}}\,\alpha^{1}_{-\frac{1}{3}}\; +28\psi^{-}_{-\frac{1}{6}}\,\psi^{-}_{+\frac{1}{6}}\,\bar\alpha^{2}_{-\frac{2}{3}}\,\bar\alpha^{1}_{-\frac{1}{3}}\notag\\
 &\quad -14\psi^{-}_{+\frac{1}{6}}\,\bar\psi^{-}_{-\frac{1}{6}}\,\alpha^{2}_{-\frac{2}{3}}\,\bar\alpha^{1}_{-\frac{1}{3}}\; +52\psi^{-}_{+\frac{1}{6}}\,\bar\psi^{-}_{-\frac{7}{6}}\; +52\bar\psi^{+}_{-\frac{5}{6}}\,\psi^{-}_{-\frac{1}{6}}\,\psi^{-}_{+\frac{1}{6}}\,\bar\psi^{-}_{-\frac{1}{6}}\notag\\
 &\quad -14\psi^{-}_{-\frac{1}{6}}\,\bar\psi^{-}_{+\frac{1}{6}}\,\bar\alpha^{2}_{-\frac{1}{3}}\,\alpha^{1}_{-\frac{2}{3}}\; -28\bar\psi^{-}_{-\frac{1}{6}}\,\bar\psi^{-}_{+\frac{1}{6}}\,\alpha^{1}_{-\frac{2}{3}}\,\alpha^{2}_{-\frac{1}{3}}\; -14\psi^{-}_{-\frac{1}{6}}\,\bar\psi^{-}_{+\frac{1}{6}}\,\alpha^{2}_{-\frac{1}{3}}\,\bar\alpha^{1}_{-\frac{2}{3}}\notag\\
 &\quad +14\psi^{-}_{-\frac{1}{6}}\,\bar\psi^{-}_{+\frac{1}{6}}\,\bar\alpha^{2}_{-\frac{2}{3}}\,\alpha^{1}_{-\frac{1}{3}}\; +28\bar\psi^{-}_{-\frac{1}{6}}\,\bar\psi^{-}_{+\frac{1}{6}}\,\alpha^{1}_{-\frac{1}{3}}\,\alpha^{2}_{-\frac{2}{3}}\; +14\psi^{-}_{-\frac{1}{6}}\,\bar\psi^{-}_{+\frac{1}{6}}\,\alpha^{2}_{-\frac{2}{3}}\,\bar\alpha^{1}_{-\frac{1}{3}}\notag\\
 &\quad +52\psi^{-}_{-\frac{7}{6}}\,\bar\psi^{-}_{+\frac{1}{6}}\; -52\psi^{-}_{-\frac{1}{6}}\,\psi^{+}_{-\frac{5}{6}}\,\bar\psi^{-}_{-\frac{1}{6}}\,\bar\psi^{-}_{+\frac{1}{6}}\; +47\psi^{-}_{+\frac{1}{6}}\,\bar\psi^{-}_{+\frac{1}{6}}\,\bar\alpha^{2}_{-\frac{2}{3}}\,\alpha^{1}_{-\frac{2}{3}}\notag\\
 &\quad -47\psi^{-}_{+\frac{1}{6}}\,\bar\psi^{-}_{+\frac{1}{6}}\,\alpha^{2}_{-\frac{2}{3}}\,\bar\alpha^{1}_{-\frac{2}{3}}\; +150\psi^{-}_{+\frac{1}{6}}\,\bar\psi^{-}_{+\frac{1}{6}}\,\bar\alpha^{2}_{-\frac{1}{3}}\,\bar\alpha^{2}_{-\frac{1}{3}}\,\alpha^{1}_{-\frac{1}{3}}\,\alpha^{1}_{-\frac{1}{3}}\notag\\
 &\quad -300\psi^{-}_{+\frac{1}{6}}\,\bar\psi^{-}_{+\frac{1}{6}}\,\bar\alpha^{2}_{-\frac{1}{3}}\,\alpha^{1}_{-\frac{1}{3}}\,\alpha^{2}_{-\frac{1}{3}}\,\bar\alpha^{1}_{-\frac{1}{3}}\; +150\psi^{-}_{+\frac{1}{6}}\,\bar\psi^{-}_{+\frac{1}{6}}\,\alpha^{2}_{-\frac{1}{3}}\,\alpha^{2}_{-\frac{1}{3}}\,\bar\alpha^{1}_{-\frac{1}{3}}\,\bar\alpha^{1}_{-\frac{1}{3}}\notag\\
 &\quad +52\bar\psi^{+}_{-\frac{7}{6}}\,\psi^{-}_{-\frac{1}{6}}\,\psi^{-}_{+\frac{1}{6}}\,\bar\psi^{-}_{+\frac{1}{6}}\; -52\psi^{-}_{+\frac{1}{6}}\,\psi^{+}_{-\frac{7}{6}}\,\bar\psi^{-}_{-\frac{1}{6}}\,\bar\psi^{-}_{+\frac{1}{6}}\Bigr)\Biggr]\ket{\Omega}_{(3)}.
 \label{eq:singlet-A1}
\end{align}

\begingroup
\allowdisplaybreaks[3]
\setlength{\jot}{1.5pt}
\begin{align}
{}&\sqrt{\frac{11}{14}}\Pi_3\Bigl[\frac{2}{9\sqrt{13}}\Bigl(\notag\\*
 &\quad 3\bar\alpha^{2,(a)}_{-1}\,\alpha^{1,(a)}_{-1} -6\bar\alpha^{2,(a)}_{-1}\,\alpha^{1,(b)}_{-1} +3\bar\alpha^{2,(a)}_{-1}\,\alpha^{1,(c)}_{-1} +3\bar\alpha^{2,(c)}_{-1}\,\alpha^{1,(a)}_{-1} -3\bar\alpha^{2,(c)}_{-1}\,\alpha^{1,(c)}_{-1}\notag\\
 &\quad -3\alpha^{2,(a)}_{-1}\,\bar\alpha^{1,(a)}_{-1} +6\alpha^{2,(a)}_{-1}\,\bar\alpha^{1,(b)}_{-1} -3\alpha^{2,(a)}_{-1}\,\bar\alpha^{1,(c)}_{-1} -3\alpha^{2,(c)}_{-1}\,\bar\alpha^{1,(a)}_{-1} +3\alpha^{2,(c)}_{-1}\,\bar\alpha^{1,(c)}_{-1}\notag\\
 &\quad +3\bar\psi^{+,(a)}_{-\frac32}\,\psi^{-,(a)}_{-\frac12} -6\bar\psi^{+,(a)}_{-\frac32}\,\psi^{-,(b)}_{-\frac12} +3\bar\psi^{+,(a)}_{-\frac32}\,\psi^{-,(c)}_{-\frac12} +3\bar\psi^{+,(c)}_{-\frac32}\,\psi^{-,(a)}_{-\frac12} -3\bar\psi^{+,(c)}_{-\frac32}\,\psi^{-,(c)}_{-\frac12}\notag\\
 &\quad -3\bar\psi^{+,(a)}_{-\frac12}\,\psi^{-,(a)}_{-\frac32} +6\bar\psi^{+,(a)}_{-\frac12}\,\psi^{-,(b)}_{-\frac32} -3\bar\psi^{+,(a)}_{-\frac12}\,\psi^{-,(c)}_{-\frac32} -3\bar\psi^{+,(c)}_{-\frac12}\,\psi^{-,(a)}_{-\frac32} +3\bar\psi^{+,(c)}_{-\frac12}\,\psi^{-,(c)}_{-\frac32}\notag\\
 &\quad -3\psi^{+,(a)}_{-\frac32}\,\bar\psi^{-,(a)}_{-\frac12} +6\psi^{+,(a)}_{-\frac32}\,\bar\psi^{-,(b)}_{-\frac12} -3\psi^{+,(a)}_{-\frac32}\,\bar\psi^{-,(c)}_{-\frac12} -3\psi^{+,(c)}_{-\frac32}\,\bar\psi^{-,(a)}_{-\frac12} +3\psi^{+,(c)}_{-\frac32}\,\bar\psi^{-,(c)}_{-\frac12}\notag\\
 &\quad +3\psi^{+,(a)}_{-\frac12}\,\bar\psi^{-,(a)}_{-\frac32} -6\psi^{+,(a)}_{-\frac12}\,\bar\psi^{-,(b)}_{-\frac32} +3\psi^{+,(a)}_{-\frac12}\,\bar\psi^{-,(c)}_{-\frac32} +3\psi^{+,(c)}_{-\frac12}\,\bar\psi^{-,(a)}_{-\frac32} -3\psi^{+,(c)}_{-\frac12}\,\bar\psi^{-,(c)}_{-\frac32}\notag\\
 &\quad +8\bar\psi^{+,(a)}_{-\frac12}\,\psi^{-,(a)}_{-\frac12}\,\psi^{+,(a)}_{-\frac12}\,\bar\psi^{-,(a)}_{-\frac12} -\bar\psi^{+,(a)}_{-\frac12}\,\psi^{-,(a)}_{-\frac12}\,\psi^{+,(a)}_{-\frac12}\,\bar\psi^{-,(b)}_{-\frac12}\notag\\
 &\quad -7\bar\psi^{+,(a)}_{-\frac12}\,\psi^{-,(a)}_{-\frac12}\,\psi^{+,(a)}_{-\frac12}\,\bar\psi^{-,(c)}_{-\frac12} -\bar\psi^{+,(a)}_{-\frac12}\,\psi^{-,(a)}_{-\frac12}\,\psi^{+,(b)}_{-\frac12}\,\bar\psi^{-,(a)}_{-\frac12}\notag\\
 &\quad -4\bar\psi^{+,(a)}_{-\frac12}\,\psi^{-,(a)}_{-\frac12}\,\psi^{+,(b)}_{-\frac12}\,\bar\psi^{-,(b)}_{-\frac12} +5\bar\psi^{+,(a)}_{-\frac12}\,\psi^{-,(a)}_{-\frac12}\,\psi^{+,(b)}_{-\frac12}\,\bar\psi^{-,(c)}_{-\frac12}\notag\\
 &\quad -7\bar\psi^{+,(a)}_{-\frac12}\,\psi^{-,(a)}_{-\frac12}\,\psi^{+,(c)}_{-\frac12}\,\bar\psi^{-,(a)}_{-\frac12} +5\bar\psi^{+,(a)}_{-\frac12}\,\psi^{-,(a)}_{-\frac12}\,\psi^{+,(c)}_{-\frac12}\,\bar\psi^{-,(b)}_{-\frac12}\notag\\
 &\quad +2\bar\psi^{+,(a)}_{-\frac12}\,\psi^{-,(a)}_{-\frac12}\,\psi^{+,(c)}_{-\frac12}\,\bar\psi^{-,(c)}_{-\frac12} -\bar\psi^{+,(a)}_{-\frac12}\,\psi^{-,(b)}_{-\frac12}\,\psi^{+,(a)}_{-\frac12}\,\bar\psi^{-,(a)}_{-\frac12}\notag\\
 &\quad -4\bar\psi^{+,(a)}_{-\frac12}\,\psi^{-,(b)}_{-\frac12}\,\psi^{+,(a)}_{-\frac12}\,\bar\psi^{-,(b)}_{-\frac12} +5\bar\psi^{+,(a)}_{-\frac12}\,\psi^{-,(b)}_{-\frac12}\,\psi^{+,(a)}_{-\frac12}\,\bar\psi^{-,(c)}_{-\frac12}\notag\\
 &\quad -4\bar\psi^{+,(a)}_{-\frac12}\,\psi^{-,(b)}_{-\frac12}\,\psi^{+,(b)}_{-\frac12}\,\bar\psi^{-,(a)}_{-\frac12} -\bar\psi^{+,(a)}_{-\frac12}\,\psi^{-,(b)}_{-\frac12}\,\psi^{+,(b)}_{-\frac12}\,\bar\psi^{-,(b)}_{-\frac12}\notag\\
 &\quad +5\bar\psi^{+,(a)}_{-\frac12}\,\psi^{-,(b)}_{-\frac12}\,\psi^{+,(b)}_{-\frac12}\,\bar\psi^{-,(c)}_{-\frac12} +5\bar\psi^{+,(a)}_{-\frac12}\,\psi^{-,(b)}_{-\frac12}\,\psi^{+,(c)}_{-\frac12}\,\bar\psi^{-,(a)}_{-\frac12}\notag\\
 &\quad +5\bar\psi^{+,(a)}_{-\frac12}\,\psi^{-,(b)}_{-\frac12}\,\psi^{+,(c)}_{-\frac12}\,\bar\psi^{-,(b)}_{-\frac12} -10\bar\psi^{+,(a)}_{-\frac12}\,\psi^{-,(b)}_{-\frac12}\,\psi^{+,(c)}_{-\frac12}\,\bar\psi^{-,(c)}_{-\frac12}\notag\\
 &\quad -7\bar\psi^{+,(a)}_{-\frac12}\,\psi^{-,(c)}_{-\frac12}\,\psi^{+,(a)}_{-\frac12}\,\bar\psi^{-,(a)}_{-\frac12} +5\bar\psi^{+,(a)}_{-\frac12}\,\psi^{-,(c)}_{-\frac12}\,\psi^{+,(a)}_{-\frac12}\,\bar\psi^{-,(b)}_{-\frac12}\notag\\
 &\quad +2\bar\psi^{+,(a)}_{-\frac12}\,\psi^{-,(c)}_{-\frac12}\,\psi^{+,(a)}_{-\frac12}\,\bar\psi^{-,(c)}_{-\frac12} +5\bar\psi^{+,(a)}_{-\frac12}\,\psi^{-,(c)}_{-\frac12}\,\psi^{+,(b)}_{-\frac12}\,\bar\psi^{-,(a)}_{-\frac12}\notag\\
 &\quad +5\bar\psi^{+,(a)}_{-\frac12}\,\psi^{-,(c)}_{-\frac12}\,\psi^{+,(b)}_{-\frac12}\,\bar\psi^{-,(b)}_{-\frac12} -10\bar\psi^{+,(a)}_{-\frac12}\,\psi^{-,(c)}_{-\frac12}\,\psi^{+,(b)}_{-\frac12}\,\bar\psi^{-,(c)}_{-\frac12}\notag\\
 &\quad +2\bar\psi^{+,(a)}_{-\frac12}\,\psi^{-,(c)}_{-\frac12}\,\psi^{+,(c)}_{-\frac12}\,\bar\psi^{-,(a)}_{-\frac12} -10\bar\psi^{+,(a)}_{-\frac12}\,\psi^{-,(c)}_{-\frac12}\,\psi^{+,(c)}_{-\frac12}\,\bar\psi^{-,(b)}_{-\frac12}\notag\\
 &\quad +8\bar\psi^{+,(a)}_{-\frac12}\,\psi^{-,(c)}_{-\frac12}\,\psi^{+,(c)}_{-\frac12}\,\bar\psi^{-,(c)}_{-\frac12} -7\bar\psi^{+,(c)}_{-\frac12}\,\psi^{-,(a)}_{-\frac12}\,\psi^{+,(a)}_{-\frac12}\,\bar\psi^{-,(a)}_{-\frac12}\notag\\
 &\quad +5\bar\psi^{+,(c)}_{-\frac12}\,\psi^{-,(a)}_{-\frac12}\,\psi^{+,(a)}_{-\frac12}\,\bar\psi^{-,(b)}_{-\frac12} +2\bar\psi^{+,(c)}_{-\frac12}\,\psi^{-,(a)}_{-\frac12}\,\psi^{+,(a)}_{-\frac12}\,\bar\psi^{-,(c)}_{-\frac12}\notag\\
 &\quad +5\bar\psi^{+,(c)}_{-\frac12}\,\psi^{-,(a)}_{-\frac12}\,\psi^{+,(b)}_{-\frac12}\,\bar\psi^{-,(a)}_{-\frac12} +5\bar\psi^{+,(c)}_{-\frac12}\,\psi^{-,(a)}_{-\frac12}\,\psi^{+,(b)}_{-\frac12}\,\bar\psi^{-,(b)}_{-\frac12}\notag\\
 &\quad -10\bar\psi^{+,(c)}_{-\frac12}\,\psi^{-,(a)}_{-\frac12}\,\psi^{+,(b)}_{-\frac12}\,\bar\psi^{-,(c)}_{-\frac12} +2\bar\psi^{+,(c)}_{-\frac12}\,\psi^{-,(a)}_{-\frac12}\,\psi^{+,(c)}_{-\frac12}\,\bar\psi^{-,(a)}_{-\frac12}\notag\\
 &\quad -10\bar\psi^{+,(c)}_{-\frac12}\,\psi^{-,(a)}_{-\frac12}\,\psi^{+,(c)}_{-\frac12}\,\bar\psi^{-,(b)}_{-\frac12} +8\bar\psi^{+,(c)}_{-\frac12}\,\psi^{-,(a)}_{-\frac12}\,\psi^{+,(c)}_{-\frac12}\,\bar\psi^{-,(c)}_{-\frac12}\notag\\
 &\quad +2\bar\psi^{+,(c)}_{-\frac12}\,\psi^{-,(c)}_{-\frac12}\,\psi^{+,(a)}_{-\frac12}\,\bar\psi^{-,(a)}_{-\frac12} -10\bar\psi^{+,(c)}_{-\frac12}\,\psi^{-,(c)}_{-\frac12}\,\psi^{+,(a)}_{-\frac12}\,\bar\psi^{-,(b)}_{-\frac12}\notag\\
 &\quad +8\bar\psi^{+,(c)}_{-\frac12}\,\psi^{-,(c)}_{-\frac12}\,\psi^{+,(a)}_{-\frac12}\,\bar\psi^{-,(c)}_{-\frac12} +8\bar\psi^{+,(c)}_{-\frac12}\,\psi^{-,(c)}_{-\frac12}\,\psi^{+,(c)}_{-\frac12}\,\bar\psi^{-,(a)}_{-\frac12}\notag\\
 &\quad -8\bar\psi^{+,(c)}_{-\frac12}\,\psi^{-,(c)}_{-\frac12}\,\psi^{+,(c)}_{-\frac12}\,\bar\psi^{-,(c)}_{-\frac12}\Bigr)\ket{0_a0_b0_c}_L\otimes\ket{R_{ab}}_R\Bigr]\notag\\
 &+\sqrt{\frac{3}{14}}\Bigl[\frac{1}{9\sqrt{858}}\Bigl(\notag\\*
 &\quad -49\psi^-_{-\frac76}\,\bar\psi^-_{+\frac16} +49\psi^-_{-\frac56}\,\bar\psi^-_{-\frac16} +49\psi^-_{-\frac16}\,\bar\psi^-_{-\frac56} -49\psi^-_{+\frac16}\,\bar\psi^-_{-\frac76} -34\psi^-_{-\frac16}\,\psi^-_{+\frac16}\,\bar\alpha^2_{-\frac23}\,\bar\alpha^1_{-\frac13}\notag\\
 &\quad +34\psi^-_{-\frac16}\,\psi^-_{+\frac16}\,\bar\alpha^2_{-\frac13}\,\bar\alpha^1_{-\frac23} -53\psi^-_{-\frac16}\,\bar\psi^-_{-\frac16}\,\bar\alpha^2_{-\frac13}\,\alpha^1_{-\frac13} +53\psi^-_{-\frac16}\,\bar\psi^-_{-\frac16}\,\alpha^2_{-\frac13}\,\bar\alpha^1_{-\frac13}\notag\\
 &\quad -17\psi^-_{-\frac16}\,\bar\psi^-_{+\frac16}\,\bar\alpha^2_{-\frac23}\,\alpha^1_{-\frac13} +17\psi^-_{-\frac16}\,\bar\psi^-_{+\frac16}\,\bar\alpha^2_{-\frac13}\,\alpha^1_{-\frac23} -17\psi^-_{-\frac16}\,\bar\psi^-_{+\frac16}\,\alpha^2_{-\frac23}\,\bar\alpha^1_{-\frac13}\notag\\
 &\quad +17\psi^-_{-\frac16}\,\bar\psi^-_{+\frac16}\,\alpha^2_{-\frac13}\,\bar\alpha^1_{-\frac23} +49\psi^-_{-\frac16}\,\psi^+_{-\frac56}\,\bar\psi^-_{-\frac16}\,\bar\psi^-_{+\frac16} +17\psi^-_{+\frac16}\,\bar\psi^-_{-\frac16}\,\bar\alpha^2_{-\frac23}\,\alpha^1_{-\frac13}\notag\\
 &\quad -17\psi^-_{+\frac16}\,\bar\psi^-_{-\frac16}\,\bar\alpha^2_{-\frac13}\,\alpha^1_{-\frac23} +17\psi^-_{+\frac16}\,\bar\psi^-_{-\frac16}\,\alpha^2_{-\frac23}\,\bar\alpha^1_{-\frac13} -17\psi^-_{+\frac16}\,\bar\psi^-_{-\frac16}\,\alpha^2_{-\frac13}\,\bar\alpha^1_{-\frac23}\notag\\
 &\quad -50\psi^-_{+\frac16}\,\bar\psi^-_{+\frac16}\,\bar\alpha^2_{-\frac23}\,\alpha^1_{-\frac23} +50\psi^-_{+\frac16}\,\bar\psi^-_{+\frac16}\,\alpha^2_{-\frac23}\,\bar\alpha^1_{-\frac23} +49\psi^-_{+\frac16}\,\psi^+_{-\frac76}\,\bar\psi^-_{-\frac16}\,\bar\psi^-_{+\frac16}\notag\\
 &\quad +34\bar\psi^-_{-\frac16}\,\bar\psi^-_{+\frac16}\,\alpha^1_{-\frac23}\,\alpha^2_{-\frac13} -34\bar\psi^-_{-\frac16}\,\bar\psi^-_{+\frac16}\,\alpha^1_{-\frac13}\,\alpha^2_{-\frac23} -49\bar\psi^+_{-\frac76}\,\psi^-_{-\frac16}\,\psi^-_{+\frac16}\,\bar\psi^-_{+\frac16}\notag\\
 &\quad -49\bar\psi^+_{-\frac56}\,\psi^-_{-\frac16}\,\psi^-_{+\frac16}\,\bar\psi^-_{-\frac16} -60\psi^-_{+\frac16}\,\bar\psi^-_{+\frac16}\,\bar\alpha^2_{-\frac13}\,\alpha^1_{-\frac13}\,\alpha^2_{-\frac13}\,\bar\alpha^1_{-\frac13}\notag\\
 &\quad +30\psi^-_{+\frac16}\,\bar\psi^-_{+\frac16}\,\bar\alpha^2_{-\frac13}\,\bar\alpha^2_{-\frac13}\,\alpha^1_{-\frac13}\,\alpha^1_{-\frac13} +30\psi^-_{+\frac16}\,\bar\psi^-_{+\frac16}\,\alpha^2_{-\frac13}\,\alpha^2_{-\frac13}\,\bar\alpha^1_{-\frac13}\,\bar\alpha^1_{-\frac13}\Bigr)\Bigr]\ket{\Omega}_{(3)}.
\label{eq:n3-A2}
\end{align}

\begin{align}
{}&\sqrt{\frac{1}{6}}\Pi_3\Bigl[\frac{2\sqrt2}{3\sqrt{65}}\Bigl(\notag\\*
 &\quad -2\bar\alpha^{2,(a)}_{-1}\,\alpha^{1,(a)}_{-1} +4\bar\alpha^{2,(a)}_{-1}\,\alpha^{1,(b)}_{-1} -2\bar\alpha^{2,(a)}_{-1}\,\alpha^{1,(c)}_{-1} -2\bar\alpha^{2,(c)}_{-1}\,\alpha^{1,(a)}_{-1} +2\bar\alpha^{2,(c)}_{-1}\,\alpha^{1,(c)}_{-1}\notag\\
 &\quad +2\alpha^{2,(a)}_{-1}\,\bar\alpha^{1,(a)}_{-1} -4\alpha^{2,(a)}_{-1}\,\bar\alpha^{1,(b)}_{-1} +2\alpha^{2,(a)}_{-1}\,\bar\alpha^{1,(c)}_{-1} +2\alpha^{2,(c)}_{-1}\,\bar\alpha^{1,(a)}_{-1} -2\alpha^{2,(c)}_{-1}\,\bar\alpha^{1,(c)}_{-1}\notag\\
 &\quad -2\bar\psi^{+,(a)}_{-\frac32}\,\psi^{-,(a)}_{-\frac12} +4\bar\psi^{+,(a)}_{-\frac32}\,\psi^{-,(b)}_{-\frac12} -2\bar\psi^{+,(a)}_{-\frac32}\,\psi^{-,(c)}_{-\frac12} -2\bar\psi^{+,(c)}_{-\frac32}\,\psi^{-,(a)}_{-\frac12} +2\bar\psi^{+,(c)}_{-\frac32}\,\psi^{-,(c)}_{-\frac12}\notag\\
 &\quad +2\bar\psi^{+,(a)}_{-\frac12}\,\psi^{-,(a)}_{-\frac32} -4\bar\psi^{+,(a)}_{-\frac12}\,\psi^{-,(b)}_{-\frac32} +2\bar\psi^{+,(a)}_{-\frac12}\,\psi^{-,(c)}_{-\frac32} +2\bar\psi^{+,(c)}_{-\frac12}\,\psi^{-,(a)}_{-\frac32} -2\bar\psi^{+,(c)}_{-\frac12}\,\psi^{-,(c)}_{-\frac32}\notag\\
 &\quad +2\psi^{+,(a)}_{-\frac32}\,\bar\psi^{-,(a)}_{-\frac12} -4\psi^{+,(a)}_{-\frac32}\,\bar\psi^{-,(b)}_{-\frac12} +2\psi^{+,(a)}_{-\frac32}\,\bar\psi^{-,(c)}_{-\frac12} +2\psi^{+,(c)}_{-\frac32}\,\bar\psi^{-,(a)}_{-\frac12} -2\psi^{+,(c)}_{-\frac32}\,\bar\psi^{-,(c)}_{-\frac12}\notag\\
 &\quad -2\psi^{+,(a)}_{-\frac12}\,\bar\psi^{-,(a)}_{-\frac32} +4\psi^{+,(a)}_{-\frac12}\,\bar\psi^{-,(b)}_{-\frac32} -2\psi^{+,(a)}_{-\frac12}\,\bar\psi^{-,(c)}_{-\frac32} -2\psi^{+,(c)}_{-\frac12}\,\bar\psi^{-,(a)}_{-\frac32} +2\psi^{+,(c)}_{-\frac12}\,\bar\psi^{-,(c)}_{-\frac32}\notag\\
 &\quad -\bar\psi^{+,(a)}_{-\frac12}\,\psi^{-,(a)}_{-\frac12}\,\psi^{+,(a)}_{-\frac12}\,\bar\psi^{-,(a)}_{-\frac12} +5\bar\psi^{+,(a)}_{-\frac12}\,\psi^{-,(a)}_{-\frac12}\,\psi^{+,(a)}_{-\frac12}\,\bar\psi^{-,(b)}_{-\frac12}\notag\\
 &\quad -4\bar\psi^{+,(a)}_{-\frac12}\,\psi^{-,(a)}_{-\frac12}\,\psi^{+,(a)}_{-\frac12}\,\bar\psi^{-,(c)}_{-\frac12} +5\bar\psi^{+,(a)}_{-\frac12}\,\psi^{-,(a)}_{-\frac12}\,\psi^{+,(b)}_{-\frac12}\,\bar\psi^{-,(a)}_{-\frac12}\notag\\
 &\quad -6\bar\psi^{+,(a)}_{-\frac12}\,\psi^{-,(a)}_{-\frac12}\,\psi^{+,(b)}_{-\frac12}\,\bar\psi^{-,(b)}_{-\frac12} +\bar\psi^{+,(a)}_{-\frac12}\,\psi^{-,(a)}_{-\frac12}\,\psi^{+,(b)}_{-\frac12}\,\bar\psi^{-,(c)}_{-\frac12}\notag\\
 &\quad -4\bar\psi^{+,(a)}_{-\frac12}\,\psi^{-,(a)}_{-\frac12}\,\psi^{+,(c)}_{-\frac12}\,\bar\psi^{-,(a)}_{-\frac12} +\bar\psi^{+,(a)}_{-\frac12}\,\psi^{-,(a)}_{-\frac12}\,\psi^{+,(c)}_{-\frac12}\,\bar\psi^{-,(b)}_{-\frac12}\notag\\
 &\quad +3\bar\psi^{+,(a)}_{-\frac12}\,\psi^{-,(a)}_{-\frac12}\,\psi^{+,(c)}_{-\frac12}\,\bar\psi^{-,(c)}_{-\frac12} +5\bar\psi^{+,(a)}_{-\frac12}\,\psi^{-,(b)}_{-\frac12}\,\psi^{+,(a)}_{-\frac12}\,\bar\psi^{-,(a)}_{-\frac12}\notag\\
 &\quad -6\bar\psi^{+,(a)}_{-\frac12}\,\psi^{-,(b)}_{-\frac12}\,\psi^{+,(a)}_{-\frac12}\,\bar\psi^{-,(b)}_{-\frac12} +\bar\psi^{+,(a)}_{-\frac12}\,\psi^{-,(b)}_{-\frac12}\,\psi^{+,(a)}_{-\frac12}\,\bar\psi^{-,(c)}_{-\frac12}\notag\\
 &\quad -6\bar\psi^{+,(a)}_{-\frac12}\,\psi^{-,(b)}_{-\frac12}\,\psi^{+,(b)}_{-\frac12}\,\bar\psi^{-,(a)}_{-\frac12} +5\bar\psi^{+,(a)}_{-\frac12}\,\psi^{-,(b)}_{-\frac12}\,\psi^{+,(b)}_{-\frac12}\,\bar\psi^{-,(b)}_{-\frac12}\notag\\
 &\quad +\bar\psi^{+,(a)}_{-\frac12}\,\psi^{-,(b)}_{-\frac12}\,\psi^{+,(b)}_{-\frac12}\,\bar\psi^{-,(c)}_{-\frac12} +\bar\psi^{+,(a)}_{-\frac12}\,\psi^{-,(b)}_{-\frac12}\,\psi^{+,(c)}_{-\frac12}\,\bar\psi^{-,(a)}_{-\frac12}\notag\\
 &\quad +\bar\psi^{+,(a)}_{-\frac12}\,\psi^{-,(b)}_{-\frac12}\,\psi^{+,(c)}_{-\frac12}\,\bar\psi^{-,(b)}_{-\frac12} -2\bar\psi^{+,(a)}_{-\frac12}\,\psi^{-,(b)}_{-\frac12}\,\psi^{+,(c)}_{-\frac12}\,\bar\psi^{-,(c)}_{-\frac12}\notag\\
 &\quad -4\bar\psi^{+,(a)}_{-\frac12}\,\psi^{-,(c)}_{-\frac12}\,\psi^{+,(a)}_{-\frac12}\,\bar\psi^{-,(a)}_{-\frac12} +\bar\psi^{+,(a)}_{-\frac12}\,\psi^{-,(c)}_{-\frac12}\,\psi^{+,(a)}_{-\frac12}\,\bar\psi^{-,(b)}_{-\frac12}\notag\\
 &\quad +3\bar\psi^{+,(a)}_{-\frac12}\,\psi^{-,(c)}_{-\frac12}\,\psi^{+,(a)}_{-\frac12}\,\bar\psi^{-,(c)}_{-\frac12} +\bar\psi^{+,(a)}_{-\frac12}\,\psi^{-,(c)}_{-\frac12}\,\psi^{+,(b)}_{-\frac12}\,\bar\psi^{-,(a)}_{-\frac12}\notag\\
 &\quad +\bar\psi^{+,(a)}_{-\frac12}\,\psi^{-,(c)}_{-\frac12}\,\psi^{+,(b)}_{-\frac12}\,\bar\psi^{-,(b)}_{-\frac12} -2\bar\psi^{+,(a)}_{-\frac12}\,\psi^{-,(c)}_{-\frac12}\,\psi^{+,(b)}_{-\frac12}\,\bar\psi^{-,(c)}_{-\frac12}\notag\\
 &\quad +3\bar\psi^{+,(a)}_{-\frac12}\,\psi^{-,(c)}_{-\frac12}\,\psi^{+,(c)}_{-\frac12}\,\bar\psi^{-,(a)}_{-\frac12} -2\bar\psi^{+,(a)}_{-\frac12}\,\psi^{-,(c)}_{-\frac12}\,\psi^{+,(c)}_{-\frac12}\,\bar\psi^{-,(b)}_{-\frac12}\notag\\
 &\quad -\bar\psi^{+,(a)}_{-\frac12}\,\psi^{-,(c)}_{-\frac12}\,\psi^{+,(c)}_{-\frac12}\,\bar\psi^{-,(c)}_{-\frac12} -4\bar\psi^{+,(c)}_{-\frac12}\,\psi^{-,(a)}_{-\frac12}\,\psi^{+,(a)}_{-\frac12}\,\bar\psi^{-,(a)}_{-\frac12}\notag\\
 &\quad +\bar\psi^{+,(c)}_{-\frac12}\,\psi^{-,(a)}_{-\frac12}\,\psi^{+,(a)}_{-\frac12}\,\bar\psi^{-,(b)}_{-\frac12} +3\bar\psi^{+,(c)}_{-\frac12}\,\psi^{-,(a)}_{-\frac12}\,\psi^{+,(a)}_{-\frac12}\,\bar\psi^{-,(c)}_{-\frac12}\notag\\
 &\quad +\bar\psi^{+,(c)}_{-\frac12}\,\psi^{-,(a)}_{-\frac12}\,\psi^{+,(b)}_{-\frac12}\,\bar\psi^{-,(a)}_{-\frac12} +\bar\psi^{+,(c)}_{-\frac12}\,\psi^{-,(a)}_{-\frac12}\,\psi^{+,(b)}_{-\frac12}\,\bar\psi^{-,(b)}_{-\frac12}\notag\\
 &\quad -2\bar\psi^{+,(c)}_{-\frac12}\,\psi^{-,(a)}_{-\frac12}\,\psi^{+,(b)}_{-\frac12}\,\bar\psi^{-,(c)}_{-\frac12} +3\bar\psi^{+,(c)}_{-\frac12}\,\psi^{-,(a)}_{-\frac12}\,\psi^{+,(c)}_{-\frac12}\,\bar\psi^{-,(a)}_{-\frac12}\notag\\
 &\quad -2\bar\psi^{+,(c)}_{-\frac12}\,\psi^{-,(a)}_{-\frac12}\,\psi^{+,(c)}_{-\frac12}\,\bar\psi^{-,(b)}_{-\frac12} -\bar\psi^{+,(c)}_{-\frac12}\,\psi^{-,(a)}_{-\frac12}\,\psi^{+,(c)}_{-\frac12}\,\bar\psi^{-,(c)}_{-\frac12}\notag\\
 &\quad +3\bar\psi^{+,(c)}_{-\frac12}\,\psi^{-,(c)}_{-\frac12}\,\psi^{+,(a)}_{-\frac12}\,\bar\psi^{-,(a)}_{-\frac12} -2\bar\psi^{+,(c)}_{-\frac12}\,\psi^{-,(c)}_{-\frac12}\,\psi^{+,(a)}_{-\frac12}\,\bar\psi^{-,(b)}_{-\frac12}\notag\\
 &\quad -\bar\psi^{+,(c)}_{-\frac12}\,\psi^{-,(c)}_{-\frac12}\,\psi^{+,(a)}_{-\frac12}\,\bar\psi^{-,(c)}_{-\frac12} -\bar\psi^{+,(c)}_{-\frac12}\,\psi^{-,(c)}_{-\frac12}\,\psi^{+,(c)}_{-\frac12}\,\bar\psi^{-,(a)}_{-\frac12}\notag\\
 &\quad +\bar\psi^{+,(c)}_{-\frac12}\,\psi^{-,(c)}_{-\frac12}\,\psi^{+,(c)}_{-\frac12}\,\bar\psi^{-,(c)}_{-\frac12}\Bigr)\ket{0_a0_b0_c}_L\otimes\ket{R_{ab}}_R\Bigr]\notag\\
 &+\sqrt{\frac{5}{6}}\Bigl[\frac{1}{54\sqrt{13}}\Bigl(\notag\\*
 &\quad 40\psi^-_{-\frac76}\,\bar\psi^-_{+\frac16} -40\psi^-_{-\frac56}\,\bar\psi^-_{-\frac16} -40\psi^-_{-\frac16}\,\bar\psi^-_{-\frac56} +40\psi^-_{+\frac16}\,\bar\psi^-_{-\frac76} -20\psi^-_{-\frac16}\,\psi^-_{+\frac16}\,\bar\alpha^2_{-\frac23}\,\bar\alpha^1_{-\frac13}\notag\\
 &\quad +20\psi^-_{-\frac16}\,\psi^-_{+\frac16}\,\bar\alpha^2_{-\frac13}\,\bar\alpha^1_{-\frac23} -100\psi^-_{-\frac16}\,\bar\psi^-_{-\frac16}\,\bar\alpha^2_{-\frac13}\,\alpha^1_{-\frac13} +100\psi^-_{-\frac16}\,\bar\psi^-_{-\frac16}\,\alpha^2_{-\frac13}\,\bar\alpha^1_{-\frac13}\notag\\
 &\quad -10\psi^-_{-\frac16}\,\bar\psi^-_{+\frac16}\,\bar\alpha^2_{-\frac23}\,\alpha^1_{-\frac13} +10\psi^-_{-\frac16}\,\bar\psi^-_{+\frac16}\,\bar\alpha^2_{-\frac13}\,\alpha^1_{-\frac23} -10\psi^-_{-\frac16}\,\bar\psi^-_{+\frac16}\,\alpha^2_{-\frac23}\,\bar\alpha^1_{-\frac13}\notag\\
 &\quad +10\psi^-_{-\frac16}\,\bar\psi^-_{+\frac16}\,\alpha^2_{-\frac13}\,\bar\alpha^1_{-\frac23} -40\psi^-_{-\frac16}\,\psi^+_{-\frac56}\,\bar\psi^-_{-\frac16}\,\bar\psi^-_{+\frac16} +10\psi^-_{+\frac16}\,\bar\psi^-_{-\frac16}\,\bar\alpha^2_{-\frac23}\,\alpha^1_{-\frac13}\notag\\
 &\quad -10\psi^-_{+\frac16}\,\bar\psi^-_{-\frac16}\,\bar\alpha^2_{-\frac13}\,\alpha^1_{-\frac23} +10\psi^-_{+\frac16}\,\bar\psi^-_{-\frac16}\,\alpha^2_{-\frac23}\,\bar\alpha^1_{-\frac13} -10\psi^-_{+\frac16}\,\bar\psi^-_{-\frac16}\,\alpha^2_{-\frac13}\,\bar\alpha^1_{-\frac23}\notag\\
 &\quad +5\psi^-_{+\frac16}\,\bar\psi^-_{+\frac16}\,\bar\alpha^2_{-\frac23}\,\alpha^1_{-\frac23} -5\psi^-_{+\frac16}\,\bar\psi^-_{+\frac16}\,\alpha^2_{-\frac23}\,\bar\alpha^1_{-\frac23} -40\psi^-_{+\frac16}\,\psi^+_{-\frac76}\,\bar\psi^-_{-\frac16}\,\bar\psi^-_{+\frac16}\notag\\
 &\quad +20\bar\psi^-_{-\frac16}\,\bar\psi^-_{+\frac16}\,\alpha^1_{-\frac23}\,\alpha^2_{-\frac13} -20\bar\psi^-_{-\frac16}\,\bar\psi^-_{+\frac16}\,\alpha^1_{-\frac13}\,\alpha^2_{-\frac23} +40\bar\psi^+_{-\frac76}\,\psi^-_{-\frac16}\,\psi^-_{+\frac16}\,\bar\psi^-_{+\frac16}\notag\\
 &\quad +40\bar\psi^+_{-\frac56}\,\psi^-_{-\frac16}\,\psi^-_{+\frac16}\,\bar\psi^-_{-\frac16} +6\psi^-_{+\frac16}\,\bar\psi^-_{+\frac16}\,\bar\alpha^2_{-\frac13}\,\alpha^1_{-\frac13}\,\alpha^2_{-\frac13}\,\bar\alpha^1_{-\frac13}\notag\\
 &\quad -3\psi^-_{+\frac16}\,\bar\psi^-_{+\frac16}\,\bar\alpha^2_{-\frac13}\,\bar\alpha^2_{-\frac13}\,\alpha^1_{-\frac13}\,\alpha^1_{-\frac13} -3\psi^-_{+\frac16}\,\bar\psi^-_{+\frac16}\,\alpha^2_{-\frac13}\,\alpha^2_{-\frac13}\,\bar\alpha^1_{-\frac13}\,\bar\alpha^1_{-\frac13}\Bigr)\Bigr]\ket{\Omega}_{(3)}.
\label{eq:n3-A3}
\end{align}
\endgroup

\paragraph*{\(\boldsymbol{(\tfrac12,\tfrac32)}\)}
\begin{align}
{}&\Bigl[\frac{1}{3\sqrt{30}}\Bigl(\notag\\*
 &\quad -6\psi^-_{-\frac56}\,\psi^-_{+\frac16}\,\alpha^1_{-\frac13} +8\psi^-_{-\frac16}\,\psi^-_{+\frac16}\,\alpha^1_{-\frac13}\,\alpha^2_{-\frac13}\,\bar\alpha^1_{-\frac13} -8\psi^-_{-\frac16}\,\psi^-_{+\frac16}\,\bar\alpha^2_{-\frac13}\,\alpha^1_{-\frac13}\,\alpha^1_{-\frac13}\notag\\*
 &\quad +6\psi^-_{-\frac16}\,\psi^-_{+\frac16}\,\psi^+_{-\frac56}\,\bar\psi^-_{+\frac16}\,\alpha^1_{-\frac13} +\psi^-_{+\frac16}\,\bar\psi^-_{+\frac16}\,\alpha^1_{-\frac23}\,\alpha^1_{-\frac13}\,\alpha^2_{-\frac13}\notag\\*
 &\quad -\psi^-_{+\frac16}\,\bar\psi^-_{+\frac16}\,\alpha^1_{-\frac13}\,\alpha^1_{-\frac13}\,\alpha^2_{-\frac23}\Bigr)\Bigr]\ket{\Omega}_{(3)}.
\label{eq:n3-E2}
\end{align}

\begin{align}
\sqrt{\frac{5}{6}}\Pi_3\Bigl[\frac{2\sqrt2}{3}\Bigl(\notag\\*
 &\quad \psi^{-,(a)}_{-\frac12}\,\psi^{+,(a)}_{-\frac12}\,\alpha^{1,(a)}_{-1}\; -\psi^{-,(c)}_{-\frac12}\,\psi^{+,(a)}_{-\frac12}\,\alpha^{1,(a)}_{-1}\; +\psi^{+,(c)}_{-\frac12}\,\psi^{-,(a)}_{-\frac12}\,\alpha^{1,(a)}_{-1}\notag\\
 &\quad -\alpha^{1,(c)}_{-1}\,\psi^{-,(a)}_{-\frac12}\,\psi^{+,(a)}_{-\frac12}\; +\psi^{-,(c)}_{-\frac12}\,\psi^{+,(c)}_{-\frac12}\,\alpha^{1,(a)}_{-1}\; +\psi^{-,(c)}_{-\frac12}\,\alpha^{1,(c)}_{-1}\,\psi^{+,(a)}_{-\frac12}\notag\\
 &\quad -\psi^{+,(c)}_{-\frac12}\,\alpha^{1,(c)}_{-1}\,\psi^{-,(a)}_{-\frac12}\; -\psi^{-,(c)}_{-\frac12}\,\psi^{+,(c)}_{-\frac12}\,\alpha^{1,(c)}_{-1}\Bigr)\ket{0_a0_b0_c}_L\otimes\ket{R_{ab}}_R\Bigr]\notag\\
&+\sqrt{\frac{1}{6}}\Bigl[\frac{1}{3\sqrt5}\Bigl(\notag\\*
 &\quad \psi^-_{-\frac16}\psi^-_{+\frac16}\bar\alpha^2_{-\frac13}\alpha^1_{-\frac13}\alpha^1_{-\frac13}\; -\psi^-_{-\frac16}\psi^-_{+\frac16}\alpha^1_{-\frac13}\alpha^2_{-\frac13}\bar\alpha^1_{-\frac13}\; -3 \psi^-_{-\frac56}\psi^-_{+\frac16}\alpha^1_{-\frac13}\notag\\
 &\quad -2 \psi^-_{+\frac16}\bar\psi^-_{+\frac16}\alpha^1_{-\frac23}\alpha^1_{-\frac13}\alpha^2_{-\frac13}\; +2 \psi^-_{+\frac16}\bar\psi^-_{+\frac16}\alpha^1_{-\frac13}\alpha^1_{-\frac13}\alpha^2_{-\frac23}\notag\\
 &\quad +3 \psi^-_{-\frac16}\psi^-_{+\frac16}\psi^+_{-\frac56}\bar\psi^-_{+\frac16}\alpha^1_{-\frac13}\Bigr)\Bigr]\ket{\Omega}_{(3)}.
\label{eq:n3-E1}
\end{align} 
At $h=\frac{5}{2},j=\frac{1}{2}$, we have BPS primaries decomposition
\be
\mathcal P_{108}=\underset{\text{monotone}}{\underline{2(0,\tfrac12)}} \oplus(\tfrac12,0)\oplus3(\tfrac12,1)\oplus(\tfrac12,2)
\oplus(\tfrac32,1)\oplus(\tfrac32,2)\oplus(\tfrac52,3).
\ee
At $h=3,j=0$, we have BPS primaries decomposition
\be
\begin{aligned}
&\mathcal P_{775}= \underset{\text{monotone}}{\underline{2(0,1)} }\oplus (0,0)\oplus4(0,1)\oplus(0,2)\oplus(0,3){}\oplus8(\tfrac12,\tfrac12)\oplus3(\tfrac12,\tfrac32)\oplus(\tfrac12,\tfrac52)\\
&{}\oplus(1,0)\oplus3(1,1)\oplus5(1,2)\oplus3(\tfrac32,\tfrac12)\oplus3(\tfrac32,\tfrac32)
       \oplus2(\tfrac32,\tfrac52)\oplus(\tfrac32,\tfrac72)\\
&{}\oplus(2,1)\oplus3(2,2)\oplus(2,3){}\oplus(\tfrac52,\tfrac12)\oplus2(\tfrac52,\tfrac52)\oplus(\tfrac52,\tfrac72)\\
&{}\oplus(3,2)\oplus(3,4)\oplus(\tfrac72,\tfrac72).
\end{aligned}
\ee
Despite the large degeneracy of fortuitous states at $h=5/2,j=\frac{1}{2}$ and $h=3,j=0$, there are not many fortuitous states within each global symmetry representation. It would be interesting to have a holographic understanding of this observation. 

\bibliography{refs}

\bibliographystyle{utphys}

\end{document}